\documentclass[pra,superscriptaddress,
 reprint, amsmath,amssymb,
 aps,twocolumn
]{revtex4-2}

\usepackage{graphicx}
\usepackage{bm}
\usepackage{physics}
\usepackage{aux_tikz}
\usepackage{comment}
\usepackage{natbib}

\makeatletter
\def\bibsection{\par\addvspace{3ex}\noindent\rule{\linewidth}{0.4pt}\par\addvspace{2ex}\@nobreaktrue}
\makeatother

\begin{document}

\title{Quantum entropies in spacetime}

\author{Carla Ferradini}
\email{cferradini@phys.ethz.ch}
\affiliation{Institute for Theoretical Physics, ETH Zürich, 8093 Zürich, Switzerland}

\author{Ramona Wolf}
\affiliation{Institute for Theoretical Physics, University of Innsbruck, 6020 Innsbruck, Austria}
\author{Renato Renner}
\affiliation{Institute for Theoretical Physics, ETH Zürich, 8093 Zürich, Switzerland}

\date{December 28, 2026}

\begin{abstract}
Conditional entropies quantify the uncertainty about a quantum system given access to another. According to the standard definition, the two systems must be space-like separated. Here we introduce a conditional entropy that applies to subsystems arranged arbitrarily in spacetime, possibly time-like separated. Our entropy fulfils three desiderata: \textit{(i)} it has an operational meaning, \textit{(ii)} in the usual space-like case it reduces to the smooth min- or max-entropy, depending on an error parameter, and \textit{(iii)} it satisfies natural properties on discarding and composing information, i.e., strong subadditivity and chain rules. Furthermore, for many copies, the entropy per copy converges to a single-letter quantity. This generalises the conditional von Neumann entropy to spacetime.
\end{abstract}

\maketitle
\paragraph*{Introduction.} The conditional von Neumann entropy $H(A|B)$ of a bipartite quantum state $\rho_{AB}$ quantifies the uncertainty about~$A$ for someone who holds the system~$B$. Its one-shot versions, the smooth min- and max-entropies $H_{\min}^{\varepsilon}$ and $H_{\max}^{\varepsilon}$, characterise the performance of optimal strategies in concrete information-theoretic tasks, such as key extraction and state merging~\cite{Ren05,Horodecki_2005,Dupuis_2014,Tom16}. They satisfy strong subadditivity~\cite[Theorem~18]{TCR10} and chain rules~\cite{VDTR13}, which express how uncertainty changes when systems are discarded or combined.

These entropies require the two systems $A$ and $B$ to be distinct subsystems at a given time, i.e., their joint Hilbert space must factorise as $\cH_A\otimes \cH_B$, so that their joint state $\rho_{AB}$ is well defined. Thus, implicitly $A$ and $B$ must be \textit{space-like} separated.
However, this restriction is not natural. In quantum information processing, time is as fundamental as space, since systems are stored, transmitted and processed. 

\begin{figure}[h]
    \centering
    \begin{tikzpicture}[>=Stealth,
    lab/.style={font=\small},
    sys/.style={circle,fill,inner sep=1.3pt},
    sl/.style={<->,thick,green!70!black},
    tl/.style={<->,thick,red!75!black}]
    % axes
    \draw[->] (0,0) -- (0,4) node[above,lab] {time};
    \draw[->] (0,0) -- (4.5,0) node[right,lab] {space};
    
    \draw[dashed,gray] (0,1) -- (4,1) node[right,lab,black] (t0) {$t_0\colon$};
    \node[right,lab,inner xsep=0pt] (H0) at (t0.east) {$\mathcal{H}_A\otimes\mathcal{H}_B$};
    \draw[dashed,gray] (0,3) -- (4,3) node[right,lab,black] (t1) {$t_1\colon$};
    \node[right,lab,inner xsep=0pt] (H1) at (t1.east) {$\mathcal{H}_C\otimes\mathcal{H}_D$};
    
    \draw[thick,color=blue] (1,1) -- (3,3) (3,1) -- (1,3);
    \node[draw,color=blue,thick,fill=blue!40,minimum width=1cm,minimum height=1cm] at (2,2) {\large $U$};

    \node[sys,label={[lab]below left:$A$}]  (A) at (1,1) {};
    \node[sys,label={[lab]below right:$B$}] (B) at ( 3,1) {};
    \node[sys,label={[lab]above left:$D$}]  (C) at (1, 3) {};
    \node[sys,label={[lab]above right:$C$}] (D) at ( 3, 3) {};

    \draw[sl] (A) -- node[below,lab] {space-like} (B);
    \draw[sl] (C) -- node[above,lab] {space-like} (D);
    
    \draw[tl] (H0.north) -- node[right,lab] {time-like} (H0.north |- H1.south);
    
    \end{tikzpicture}
    \caption{\textit{Space-like and time-like separation in quantum information theory.} A unitary $U$ maps the systems $A$ and $B$ at time $t_0$ to $C$ and $D$ at time $t_1$. Systems on the same time slice, such as $A$ and $B$, are space-like separated and form a tensor product. The joint systems $AB$ and $CD$ are time-like separated. The separation of $A$ and $D$ depends on $U$: in general they are related only through $\mathcal{H}_A \otimes \mathcal{H}_B \cong \mathcal{H}_C \otimes \mathcal{H}_D$ and are not tensor factors of a common Hilbert space.}
    \label{fig:qit_separations}
\end{figure}
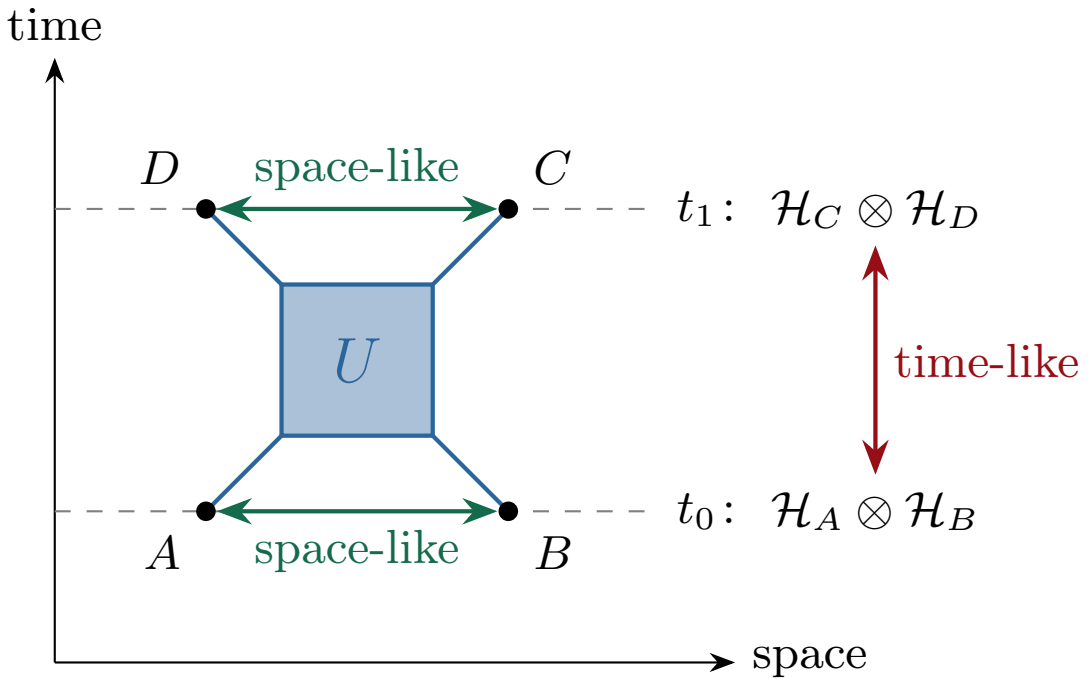

One would thus like to have a quantity which does not distinguish between space and time. It should quantify the uncertainty about a system given another, as the conditional entropy does, but for arbitrary subsystems in spacetime. For instance, in randomness generation, the output is required to be independent of any side information in its present and past~\cite{CR12,FRT13}. An entropic formulation of this requirement would need a conditional entropy where the conditioning system is not space-like separated from the output. The two types of separation are illustrated in \Cref{fig:qit_separations} for the inputs and outputs of a unitary.

In general, different subsystems in spacetime correspond to different factorisations of the same Hilbert space. For instance, given a unitary from systems $AB$ to $CD$, the systems $A$ and $D$ are generally not space-like separated and the joint Hilbert space factorises as $\cH_A\otimes \cH_B \cong \cH_C\otimes \cH_D$. Thus, there is no joint density operator $\rho_{AD}$ and conditional entropies can no longer be defined in the usual manner~\cite{WC17}. 

We therefore look for a spacetime conditional entropy
of $A$ given $D$, $\bar{H}(A|D)$, which fulfils three desiderata: \textit{(i)}~it has an operational meaning, i.e., it characterises the performance of the optimal strategy in an information-theoretic task, \textit{(ii)}~it reduces to known entropic quantities when $A$ and $D$ are space-like separated, and \textit{(iii)}~it satisfies natural properties, such as strong subadditivity and chain rules.

Generalisations of the conditional entropy and the mutual information~\footnote{For space-like separated systems, $I(A:D)=H(A)-H(A|D)$, so that the two quantities carry analogous information.} have been proposed for spacetime regions~\cite{CJQW18,fullwood_2023,GQY24,FWPV24}, for quantum processes~\cite{CE16,DGP24}, for conditioning on a subalgebra~\cite{GR24,BGR26} and for subsystems described by non-commuting algebras~\cite{GJL17,VFGK26}. To our knowledge, none of these proposals fulfils all desiderata for arbitrary subsystems in spacetime. In this paper, we define a conditional entropy for general spacetime regions through the task of detecting a disturbance of region $A$ without accessing region $D$ and show that it satisfies all our desiderata.

\paragraph*{Subsystems in spacetime.} We describe regions in spacetime via algebras. Let $\cH_P$ be a finite-dimensional Hilbert space and consider a state $\rho\in\cS(\cH_P)$. A subsystem $A$ is a unital $*$-algebra $\alg{A}\subseteq \cB(\cH_P)$ isomorphic to $\cB(\cH_A)$, i.e., a factorisation $\cH_P=\cH_A\otimes\cH_{B}$ with $\alg{A}=\cB(\cH_A)\otimes\id_{B}$. We call $d_A =\dim (\cH_A)$ the dimension of $A$ and say that $R$ is a subsystem of $A$ if $\alg{R}\subseteq\alg{A}$.

Any other subsystem $D$ corresponds to another factorisation of the same Hilbert space, into $\cH_C\otimes\cH_D$. The two factorisations are connected by a unitary $U:\cH_A\otimes\cH_B\to\cH_C\otimes\cH_D$, which need not be a time evolution, and $D$ has algebra $\alg{D}=U^\dagger(\id_C\otimes\cB(\cH_D))U$.
The usual notion of space-like separated subsystems is recovered whenever $[\alg{A},\alg{D}]=0$. Then we have $\cH_P\cong\cH_A\otimes\cH_D\otimes\cH_{H}$, for some Hilbert space $\cH_{H}$ with the remaining degrees of freedom (see, e.g.,~\cite{Zanardi_2001,ZLL04}).

\begin{figure}[h]
\centering
\begin{tikzpicture}[>=Stealth,
    lab/.style={font=\small},
    ]
    % axes
    \draw[->] (0,0) -- (0,6) node[above,lab] {time};
    \draw[->] (0,0) -- (5.25,0) node[right,lab] {space};

    \draw[dashed,gray] (0,1) -- (5,1)
    node[right,lab,black] {$t_0$};
    \draw[dashed,gray] (0,4.05) -- (5,4.05)
    node[right,lab,black] {$t_1$};
    
    \draw[thick,color=blue] (1.7,0.8) -- (1.7,2.45) -- (3.3,4.05) -- (3.3,4.6);
    \draw[thick,color=blue] (3.3,0.8) -- (3.3,2.45) -- (1.7,4.05);
    \draw[thick,color=blue] (4.4,0.8) -- (4.4,4.6);

    \draw[thick,color=blue,dotted] (1.7,4.1) -- (1.7,5);
    \node[draw,color=blue,thick,fill=blue!40,minimum width=0.9cm,minimum height=0.9cm] at (2.5,3.25) {\large $U$};

    % initial state
    \node[draw,thick,fill=gray!25,minimum width=3.6cm,minimum height=0.6cm] at (3,0.5) {$\ket{\Psi}$};

    % Alice and Bob
    \node[draw,color=red!75!black,thick,fill=red!25,text=black,minimum width=1.1cm,minimum height=0.6cm,lab] at (1.7,1.75) {$\id$ or $W$};
    \node[draw,color=green!70!black,thick,fill=green!25,text=black,minimum width=1.9cm,minimum height=0.8cm] (a) at (3.85,5) {\large $\Pi$};
    \draw[->,thick,green!70!black] (a.90) -- (3.85,5.75) node[above,lab,black] {$\checkmark$?};
    \node[lab,anchor=east] at (0.98,1.75) {Alice};
    \node[lab,anchor=east] at (2.8,5) {Bob};

    \node[lab,anchor=east] at (1.65,1.22) {$A$};
    \node[lab,anchor=west] at (3.35,1.22) {$B$};
    \node[lab,anchor=west] at (4.45,1.22) {$E$};
    \node[lab,anchor=east] at (1.65,4.33) {$D$};
    \node[lab,anchor=east] at (3.25,4.33) {$C$};
\end{tikzpicture}

\caption{\textit{The task.} The system $P\cong A\otimes B$ is in a state $\rho$ with purification $\ket{\Psi}_{PE}$. Alice either does nothing or applies a unitary $W\in \{W_k\}_{k>0}$ to $A$. Bob has to find out whether something happened, with a binary measurement $\Pi$ which commutes with all observables of $D$. In the situation depicted here, $A$ and $B$ are the inputs and $C$ and $D$ the outputs of a unitary $U$, so that Bob has access to $C$ and $E$ but not to $D$.}
\label{fig:task}
\end{figure}
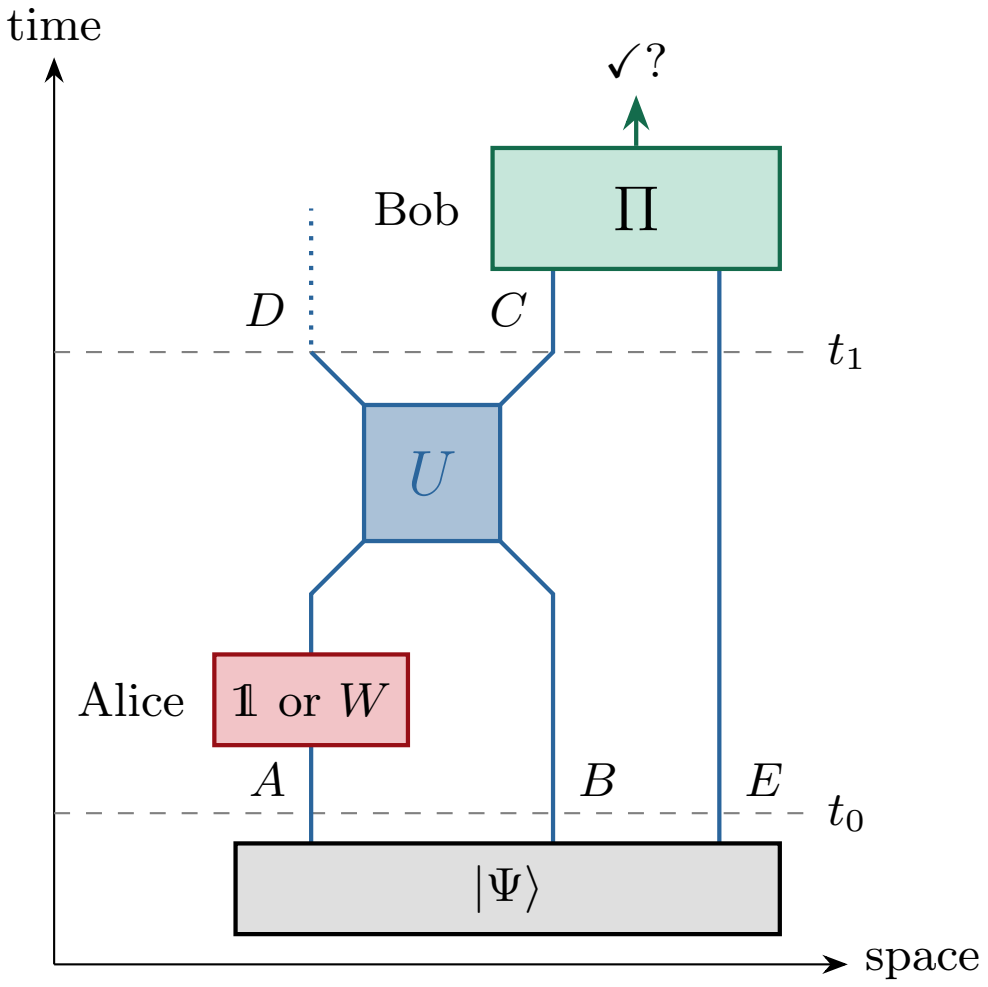

\paragraph*{The task.} 
We now describe the task, represented in~\Cref{fig:task}, that will give our definition of conditional entropy operational meaning. Let $W_0=\id,\allowbreak W_1,\allowbreak\dots,\allowbreak W_{d_A^2-1}\in\alg{A}$ be the Weyl operators of $A$~\footnote{Weyl operators form an orthogonal basis of $\cB(\cH_{A})$ and generalise Pauli operators to higher dimensions. All $W_k$ are unitaries and, except for $W_0 = \id$, have trace zero. They satisfy $\tr(W_k^\dagger W_{k'})=d_{A} \delta_{k,k'}$.}. Alice either does nothing (which corresponds to applying $W_0$) or disturbs $A$ by applying one of the $W_k$ with $k\neq0$. Bob has to find out whether a disturbance occurred, but he is not allowed to touch $D$. To this end, he can take an arbitrary purification of $\rho$, $\ket{\Psi}_{PE}\in\cH_P\otimes \cH_E$, and perform a binary measurement. The POVM element $\Pi$ associated with the outcome ``no disturbance'' must commute with all observables of $D$, i.e., $\Pi\in\alg{D}^c=\alg{D}'\otimes\cB(\cH_E)$, where $\alg{D}'$ is the commutant of the algebra of $D$ in $\cB(\cH_P)$. The choice of the purification is irrelevant since every such measurement can be reproduced on any other purification with the same outcome probabilities and, by appropriately choosing the purifying space, $\Pi$ can always be taken to be a projector~(\Cref{sec:indep_purification}).

For a given choice of measurement, there are two types of errors that can occur: false positives, i.e., no disturbance was applied, but Bob concludes the opposite, which happens with probability
\begin{equation}
    \alpha(\Pi) = \bra{\Psi}\id-\Pi\ket{\Psi} = 1-  \bra{\Psi}\Pi\ket{\Psi},
\end{equation}
and false negatives, i.e., Bob concludes that nothing happened although a disturbance was applied. A disturbance $W_k$ wrongly passes Bob's test, i.e., leads to the outcome ``no disturbance'', with probability $p_k(\Pi)=\bra{\Psi}W_k^\dagger\Pi W_k\ket{\Psi}$, whereas the undisturbed state passes with probability $p_0(\Pi)=1-\alpha(\Pi)$. We may now quantify the quality of Bob's test by counting the Weyl operators $W_k$ that pass it,
\begin{equation}
\label{eq:count}
    N(\Pi)=\sum_{k=0}^{d_A^2-1}\frac{p_k(\Pi)}{p_0(\Pi)} = \sum_{k=0}^{d_A^2-1}\frac{\bra{\Psi}W_k^\dagger\Pi W_k\ket{\Psi}}{\bra{\Psi}\Pi \ket{\Psi}},
\end{equation}
and we call $N(\Pi)$ the count of the test $\Pi$. The sum includes the identity $W_0$, i.e., the case where nothing happened, which always contributes $1$. Hence, $N(\Pi)\geq1$. Each $W_k$ contributes the ratio $p_k(\Pi)/p_0(\Pi)$, i.e., its probability of passing the test relative to that of the undisturbed state. This way Bob cannot lower the count by simply declaring a disturbance more often~\footnote{For instance, rescaling $\Pi\mapsto c\Pi$ with $c<1$ lowers every $p_k(\Pi)$ but leaves $N(\Pi)$ unchanged.}. To interpret the sum over $k$, note that a term does not contribute if Bob never classifies a disturbance with Weyl operator $W_k$ as ``no disturbance'', corresponding to $p_k(\Pi) = 0$. A test that detects every disturbance thus has count $1$. Conversely, if a disturbance caused by $W_k$ is classified as ``no disturbance'' with probability $p_k(\Pi)$ equal to $p_0(\Pi)$, this means that he could not distinguish between the two cases, and we let it contribute $1$ to the counting. The count thus becomes larger the more often Bob wrongly classifies a disturbance as ``no disturbance''. Note also that $1/N(\Pi)$ is the probability that nothing happened, given the outcome ``no disturbance'', if Alice applies a uniformly random Weyl operator, including $W_0$. Since this has the same effect as a Haar-random unitary on $A$~\footnote{The idea of considering such a Haar average has also been used in studies of the quantum causal influence between spacetime regions~\cite{Cotler_19}.}, the count does not depend on the choice of basis.

Intuitively, Bob detects a disturbance if the information about it is available outside $D$. Therefore, the smallest count he can achieve measures how many disturbances of $A$ cannot be detected outside $D$.

\paragraph*{Spacetime conditional entropy.} For $0\leq\alpha<1$, the spacetime conditional entropy of $A$ given $D$ is defined as 
\begin{equation}
    \label{def:conditional_entropy}
    \Hst{A}{D}^{\alpha}_{\rho} = \log d_A-\log\min_{\Pi \in \alg{D}^c:\;\alpha(\Pi) \leq \alpha}N(\Pi).
\end{equation}
Like the usual conditional entropy, this quantity takes values between $\pm\log d_A$~\footnote{The upper bound holds because $N(\Pi)\geq1$, as the identity is one of the Weyl operators. The lower bound holds because the trivial test $\Pi=\id$ is always allowed and has $N(\id)=d_A^2$.} and is invariant under any transformation that is unitary on both $A$ and $D$~\footnote{By this we mean any unitary $V$ on $\cH_P$ such that $V\alg{A}V^\dagger=\alg{A}$ and $V\alg{D}V^\dagger=\alg{D}$. Conjugation with $V$ maps tests to tests and the Weyl operators of $A$ to those of another basis. Since the count does not depend on the choice of basis, the entropy remains unchanged.}. Thus, we have achieved the first desideratum: $\Hst{A}{D}^{\alpha}_{\rho}$ characterises the count of the $d_A^2$ Weyl operators of $A$ that cannot be distinguished from the identity without touching $D$. Since $D$ enters only through the commutant of its algebra, the definition extends to any unital $*$-algebra $\alg{D}\subseteq\cB(\cH_P)$, not necessarily a subsystem.

As an example, consider the purely \textit{time-like} case in which $A$ evolves into $D$ under a unitary $U:\cH_A\to\cH_D$, so that $\alg{D}=U^\dagger\cB(\cH_D)U=\alg{A}$. Bob is not allowed to touch $A$ at all, and every $\Pi\in\alg{D}^c$ commutes with $\alg{A}$, hence also with the Weyl operators of $A$. Thus, $\bra{\Psi}W_k^\dagger\Pi W_k\ket{\Psi}=\bra{\Psi}\Pi\ket{\Psi}$, i.e., the disturbance is invisible to Bob. Hence, $N(\Pi)=d_A^2$ for every test, and
\begin{equation}
\label{eq:present_future}
    \Hst{A}{D}^{\alpha}_\rho=-\log d_A
\end{equation}
for every $\alpha<1$ and every state $\rho$, even if it is entangled with the purifying system $E$. 

This is the same value that a maximally entangled state achieves in the space-like case for the conditional von Neumann entropy, which gives a way of interpreting time-like correlations: conditioning on the future of $A$ is as strong as conditioning on a system maximally entangled with $A$ on the same time slice.

\paragraph*{Space-like systems: recovery of min-entropy.} We now address our second desideratum and show that, for space-like separated subsystems, i.e., $[\alg{A},\alg{D}]=0$, the spacetime conditional entropy reduces to the smooth conditional min-entropy~\cite{Ren05,Tom16} $H_{\min}^{\varepsilon}(A|D)_\rho$ on the well-defined state $\rho_{AD}$. 

Let us first give an intuition behind the space-like setup when we allow for no errors. Consider a split of $A$ into two parts, $A\cong R\otimes T$. The count does not depend on the choice of basis. Hence, we can evaluate it with the products of the $d_R^2$ Weyl operators of $R$ and the $d_T^2$ Weyl operators of $T$. If $R$ is decoupled from $D$, i.e., $\rho_{RD}=\tau_R\otimes\rho_D$, where $\tau_R$ is the maximally mixed state, then $R$ is maximally entangled with a system $\tilde{R}$ held by Bob. Since every non-trivial Weyl operator of $R$ maps the maximally entangled state to an orthogonal one, Bob can perform a Bell measurement on $R\tilde{R}$ and detect every disturbance of $R$ with certainty and without false positives~\footnote{Conversely, this is possible only if $R$ is decoupled from $D$. For the corresponding condition beyond the space-like case, see~\Cref{sec:perfect_success_char}.}. For the disturbances of $A$ this means that, for each Weyl operator of $T$, its products with the Weyl operators of $R$ pass the test with probabilities that add up to at most one. Hence, the test has count $N(\Pi)\leq d_T^2$, so that $\Hst{A}{D}^{0}_\rho\geq2\log d_R-\log d_A$. By the decoupling theorem~\cite{Dupuis_2014}, the largest subsystem of $A$ that can be approximately decoupled from $D$ has size satisfying $2\log d_R-\log d_A\approx H_{\min}^{\varepsilon}(A|D)_\rho$ (\Cref{sec:decoupling}). 
This observation suggests that the spacetime conditional entropy is at least as large as the min-entropy. Indeed, once we allow for errors in our task, $\Hst{A}{D}^{\alpha}_\rho$ is bounded from below, and also from above, in terms of the smooth min-entropy.

For the lower bound we have to construct a test that misses few disturbances. The count of a test compares how often it accepts Bob's state with how often it accepts the state he would hold if $A$ were replaced by a maximally mixed system. If the min-entropy of $A$ given $D$ is large, these two states have small overlap, and the test which distinguishes them gives, for $\varepsilon\geq0$ and $\eta>0$ with $\delta=\eta+\varepsilon<1$~(\Cref{lemma:lower_bound}),
\begin{equation}
\label{eq:lower}
    \Hst{A}{D}^{\delta}_\rho\geq H_{\min}^{\varepsilon}(A|D)_\rho-\log\frac{1}{\eta}-\log\frac{1}{1-\delta}.
\end{equation}

Conversely, a test with a small count $N(\Pi)$ can only exist if the min-entropy of $A$ given $D$ is large. For all $\alpha\geq0$ and $\gamma>0$ with $2\alpha+4\sqrt{\gamma}<1$, we prove in~\Cref{lemma:upper_bound} that
\begin{equation}
\label{eq:upper}
    \Hst{A}{D}^{\alpha}_\rho\leq H_{\min}^{\varepsilon}(A|D)_\rho+\log\frac{1}{\gamma},
\end{equation}
with $\varepsilon=\sqrt{2\alpha+4\sqrt{\gamma}}$.

Combining \Cref{eq:upper,eq:lower} with a single error parameter $\delta\in(0,1/6)$, we obtain (\Cref{cor:sandwich})
\begin{equation}
\label{eq:sandwich}
    H_{\min}^{\delta/2}(A|D)_\rho-\log\frac{4}{\delta}\leq\Hst{A}{D}^{\delta}_\rho\leq H_{\min}^{\sqrt{6\delta}}(A|D)_\rho+2\log\frac{1}{\delta}.
\end{equation}

The spacetime conditional entropy and the smooth min-entropy hence coincide up to a change of the smoothing parameter and terms that do not scale with the size of the systems. 

\paragraph*{Properties: strong subadditivity.} Our third desideratum concerns how information behaves when systems are discarded or combined. 

Strong subadditivity expresses that forgetting information cannot decrease uncertainty. For any subsystems $A$, $D$ and $\tilde{D}$ and all $\alpha\in[0,1)$~(\Cref{thm:ssa_smooth}),
\begin{equation}
\label{eq:ssa}
    \Hst{A}{D\tilde{D}}^{\alpha}_\rho\leq\Hst{A}{D}^{\alpha}_\rho,
\end{equation}
where $D\tilde{D}$ stands for the algebra $\alg{D}\vee\alg{\tilde{D}}$ generated by the two, which need not be a subsystem. The intuition behind it is that a measurement that touches neither $D$ nor $\tilde{D}$ in particular does not touch $D$, so that every test allowed on the left-hand side is also allowed on the right-hand side. Bob thus misses at least as many disturbances on the left.

\begin{figure}[h]
    \centering
    \begin{tikzpicture}[>=Stealth,
    lab/.style={font=\small},
    sys/.style={circle,fill,inner sep=1.3pt}]
    % axes
    \draw[->] (0,0) -- (0,4) node[above,lab] {time};
    \draw[->] (0,0) -- (5.5,0) node[right,lab] {space};

    \draw[dashed,gray] (0,1) -- (5,1)
    node[right,lab,black] {$t_0$};
    \draw[dashed,gray] (0,3) -- (5,3)
    node[right,lab,black] {$t_1$};

    \draw[thick,color=blue] (1,1) -- (3,3) (3,1) -- (1,3) (4.3,1) -- (4.3,3);
    \node[draw,color=blue,thick,fill=blue!40,minimum width=1cm,minimum height=1cm] at (2,2) {\large $U$};

    \node[sys,label={[lab]below left:$A$}]  at (1,1) {};
    \node[sys,label={[lab]below right:$F$}] at (3,1) {};
    \node[sys,label={[lab]below right:$B$}] at (4.3,1) {};
    \node[sys,label={[lab]above left:$D$}]  at (1,3) {};
    \node[sys,label={[lab]above right:$C$}] at (3,3) {};
    \node[sys,label={[lab]above right:$B$}] at (4.3,3) {};

    \end{tikzpicture}
    \caption{\textit{Separations in the chain rule.} A unitary $U$ maps the systems $A$ and $F$ at time $t_0$ to $D$ and $C$ at time $t_1$, while $B$ is not acted upon. The system $B$ is space-like separated from $A$ at $t_0$ and from $D$ at $t_1$, while the separation of $A$ and $D$ depends on $U$.}
    \label{fig:chain_rule_separations}
\end{figure}
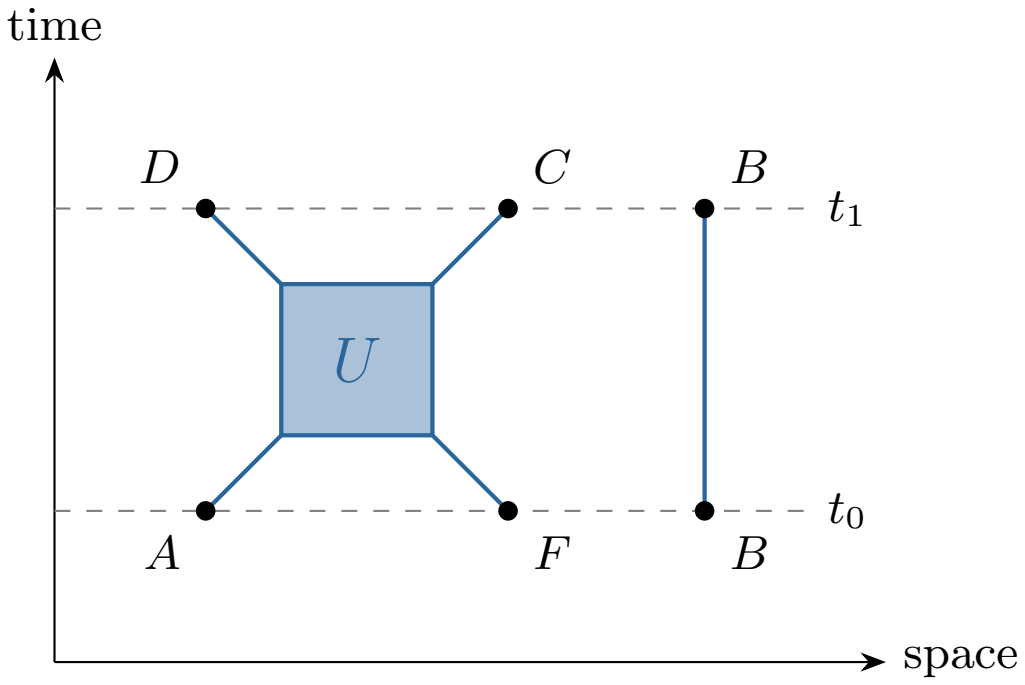

\paragraph*{Properties: chain rule.} The chain rule expresses how the information is composed in the presence of more subsystems. Let $B$ now denote any subsystem that is space-like separated from $A$, $[\alg{A},\alg{B}]=0$, so that they form a joint subsystem $AB$. If $B$ is also space-like separated from $D$ (as in~\Cref{fig:chain_rule_separations}), then, for $0<\delta\leq\frac{1}{64}$ (\Cref{eq:chain_rule}),
\begin{equation}
\label{eq:chain_smooth}
    \Hst{AB}{D}^{4\sqrt{\delta}}_\rho\geq\Hst{A}{BD}^{\delta}_\rho+\Hst{B}{D}^{\delta}_\rho-\log\frac{2}{\delta}.
\end{equation}
(A bound in the opposite direction is given in~\Cref{eq:chain_max_main} below.) The intuition behind~\Cref{eq:chain_smooth} is that Bob can combine the two optimal measurements on the right-hand side. If his count is $N_1$ for $A$ without touching $B$ and $D$, and $N_2$ for $B$ without touching $D$, then his count for $AB$ without touching $D$ is at most of the order of $N_1N_2$. The assumption $[\alg{B},\alg{D}]=0$ means that $B$ and $D$ are distinct systems, as in the usual chain rule, and $BD$ is then their composite. It can be relaxed to a condition on the averages over the Weyl operators of $B$ and $D$, with $\alg{B}\vee\alg{D}$ as the conditioning algebra (\Cref{eq:chain_rule}).

\paragraph*{Max-entropy.} The spacetime conditional entropy $\Hst{A}{D}^{\alpha}_\rho$ reduces to the smooth min-entropy for small values of $\alpha$ (\Cref{eq:sandwich}). In the opposite regime, where $\alpha=1-\varepsilon$ is close to one, Bob's test only has to accept the undisturbed state with a small probability $\varepsilon$. In this regime, the same quantity reduces to the smooth max-entropy. For space-like separated $A$ and $D$ and $0<\varepsilon<1$ (\Cref{prop:max_entropy}),
\begin{equation}
\label{eq:max_main}
    H_{\max}^{\sqrt{\varepsilon}}(A|D)_\rho\leq\Hst{A}{D}^{1-\varepsilon}_\rho\leq H_{\max}^{\sqrt{\varepsilon/32}}(A|D)_\rho+\log\frac{64}{\varepsilon}.
\end{equation}
We also notice that for space-like separated systems and every $\alpha\in[0,1)$, the spacetime conditional entropy coincides with the hypothesis-testing entropy of~\cite{DKFRR13}, $\Hst{A}{D}^{\alpha}_\rho=-H_H^{1-\alpha}(A|K)_\Psi$, where $K$ is the complement of $AD$ in a purification $\Psi$ of $\rho$ (\Cref{eq:hyp_test_identity}). The first inequality of~\Cref{eq:max_main} then follows from~\cite[Theorem~12]{RLD26}, which sharpens~\cite[Proposition~4.1]{DKFRR13}. Our definition thus extends the hypothesis-testing entropy to subsystems which are not space-like separated (see~\cite{GR24,BGR26} for hypothesis testing relative to a subalgebra). For space-like separated systems, the identity also implies that the number $M$ of messages that can be encoded by unitaries on $A$ and decoded with error $\alpha$ without access to $D$ satisfies $\log M\approx\log d_A+\Hst{A}{D}^{\alpha}_\rho$~\cite{KPTZ22}.

Since the entropy is non-decreasing in $\alpha$, the bounds of~\Cref{eq:sandwich,eq:max_main} also control the intermediate values of $\alpha$, where the entropy lies between a smooth min- and a smooth max-entropy (up to correction terms of order $\log\frac{1}{\alpha(1-\alpha)}$).
The chain rule of~\Cref{eq:chain_smooth} bounds the entropy of $AB$ only from below. It has a counterpart in the opposite direction. Under the same assumptions as in~\Cref{eq:chain_rule} and for $0<\varepsilon\leq1$ (\Cref{prop:chain_max}),
\begin{equation}
\label{eq:chain_max_main}
    \Hst{AB}{D}^{1-\varepsilon}_\rho\leq\Hst{A}{BD}^{1-\varepsilon/4}_\rho+\Hst{B}{D}^{1-\varepsilon/4}_\rho+2,
\end{equation}
in analogy to the chain rules for the smooth max-entropy~\cite{VDTR13} and for the hypothesis-testing entropy~\cite[Corollary~5.1]{DKFRR13}.

\paragraph*{Asymptotic equipartition property.} For space-like separated systems the smooth min- and max-entropies per copy converge to the conditional von Neumann entropy~\cite{TCR09}. We show that such an asymptotic behaviour also holds for arbitrary subsystems in spacetime, and that the limit again admits a single-letter expression. 
For every fixed $\delta\in(0,1)$ (\Cref{prop:many_copies}),
\begin{equation}
\label{eq:aep_main}
    \lim_{n\to\infty}\frac{1}{n}\Hst{A^n}{D^n}^{\delta}_{\rho^{\otimes n}}=D(\omega\|\bar\omega)-\log d_A=:\Hst{A}{D}_\rho,
\end{equation}
where $D(\omega\|\bar\omega)$ is the relative entropy between two states of Bob: the state $\omega$ he holds if nothing happened, and the state $\bar\omega$ he holds if $A$ is replaced by a maximally mixed state. In the situation of~\Cref{fig:task} these are $\omega_{CE}=\tr_D[U\Psi_{ABE}U^\dagger]$ and $\bar\omega_{CE}=\tr_D[U(\tau_A\otimes\Psi_{BE})U^\dagger]$. The limit does not depend on $\delta$, so that the min- and the max-entropy regime coincide. For space-like separated systems it equals the conditional von Neumann entropy, $H(A|D)_\rho$ (\Cref{thm:AEP_st}), as expected from~\Cref{eq:sandwich}, and for a system given its own future it equals $-\log d_A$, in agreement with~\Cref{eq:present_future}. 

The quantity $\Hst{A}{D}_\rho$ thus generalises the conditional von Neumann entropy to spacetime, and it inherits the properties of the one-shot entropy: it satisfies strong subadditivity, and since the correction terms in~\Cref{eq:chain_smooth,eq:chain_max_main} do not grow with $n$, the two chain rules combine to an equality (\Cref{cor:chain_limit}),
\begin{equation}
\label{eq:chain_equality}
    \Hst{AB}{D}_\rho=\Hst{A}{BD}_\rho+\Hst{B}{D}_\rho,
\end{equation}
whenever $B$ is space-like separated from $A$ and from $D$.

\paragraph*{Example: classical systems.}There is one case in which the entropy of a system given another in its past is already well defined. If a classical random variable $X$ with distribution $P_X$ is mapped onto a system $S$ by a classical-quantum channel $x\mapsto\rho_S^x$, e.g., a state preparation, one can keep a copy $\tilde{X}$ of $X$. The copy and $S$ are space-like separated in the output state
\begin{equation}
\label{eq:sigma}
    \sigma_{\tilde{X}S}=\sum_xP_X(x)\ketbra{x}_{\tilde{X}}\otimes\rho_S^x,
\end{equation}
and the entropy of $S$ given $X$ is the conditional entropy $H(S|\tilde{X})$ of this state. This is why classical information theory does not distinguish correlations in time from correlations in space.

We show that the spacetime conditional entropy recovers this value (\Cref{sec:classical_recovery}). Let $\rho$ be classical on $X$ and let the dynamics be controlled by the value of $X$, with $S$ the output system prepared in $\rho_S^x$. Although $X$ and $S$ are in general not space-like separated, for all $\alpha\in[0,1)$
\begin{equation}
\label{eq:classical_identity}
    \Hst{S}{X}^{\alpha}_\rho=\Hst{S}{\tilde{X}}^{\alpha}_\Psi,
\end{equation}
where the copy $\tilde{X}$ is a system that holds the value of $X$ in the purification $\ket{\Psi}$ of $\rho$ (\Cref{eq:cl_purification}). Intuitively, when Bob is not allowed to touch $X$ he can read its value from $\tilde{X}$, and vice versa. Together with the limit for space-like separated systems (\Cref{eq:aep_main}), this implies, for any fixed $\delta\in(0,1)$,
\begin{equation}
\label{eq:classical_limit}
    \lim_{n\to\infty}\frac{1}{n}\Hst{S^n}{X^n}^{\delta}_{\rho^{\otimes n}}=H(S|\tilde{X})_{\sigma}=\sum_xP_X(x)H(\rho_S^x).
\end{equation}
In particular, if $S$ is itself a copy of $X$, i.e., $\rho_S^x=\ketbra{x}$, the limit is zero, in accordance with $H(X|X)=0$. This does not contradict the value $-\log d_A$ of~\Cref{eq:present_future}: there the system has the same algebra as the conditioning system, whereas here only a classical abelian subalgebra of $\cB(\cH_X)$ is copied to $S$.

\paragraph*{Example: maximally mixed $A$.} We now analyse an example that connects to the Choi--Jamiołkowski isomorphism, for regions that are not space-like separated. Let $A$ and $D$ be respectively an input and an output of a unitary $U_{CD|AB}$, as in~\Cref{fig:task}, and assume that the input state is of the form $\rho_{AB}=\tau_A\otimes \rho_B$ where $\tau_A=\id_A/d_A$ is the maximally mixed state. The systems $A$ and $D$ define a quantum channel
\begin{equation}
    \cN_{D|A}(\sigma_A)=\tr_C[U(\sigma_A\otimes\rho_B)U^\dagger]
\end{equation}
with Choi--Jamiołkowski state $J_{\tilde{A}D} =  \cN_{D|A}(\Phi_{A\tilde{A}})$, where $\Phi_{A\tilde{A}}$ is the maximally entangled state. Every operator $O$ on $A$ satisfies $(O_A\otimes \id_{\tilde{A}})\ket{\Phi}_{A\tilde{A}} = (\id_{A}\otimes O^T_{\tilde{A}})\ket{\Phi}_{A\tilde{A}}$. Thus, a disturbance on $A$ cannot be distinguished from a disturbance on $\tilde{A}$, but $\tilde{A}$ and $D$ are now space-like separated. Hence, for all $\alpha\in[0,1)$ (\Cref{sec:choi_connection}),
\begin{equation}
    \Hst{A}{D}^{\alpha}_\rho = \Hst{\tilde{A}}{D}^{\alpha}_J,
\end{equation}
and all the results for space-like systems apply. In particular, from~\Cref{eq:aep_main}, we have
\begin{equation}
    \lim_{n\to\infty}\frac{1}{n}\Hst{A^n}{D^n}^{\delta}_{\rho^{\otimes n}} = H(\tilde{A}|D)_J
\end{equation}
for all $\delta\in (0,1)$.

\paragraph*{Conclusions.} 
We have introduced a conditional entropy for arbitrary subsystems in spacetime. It has an operational meaning, reduces to the smooth min- or max-entropy for space-like separated systems, depending on the error parameter, and satisfies strong subadditivity and chain rules.
Since it does not distinguish between space and time, it allows us to study arbitrary correlations in information-theoretic protocols.
For many copies, the entropy per copy converges to a single-letter quantity that generalises the conditional von Neumann entropy to spacetime.

We found that the entropy of a system $A$ given its own future is $-\log d_A$, independently of the state. This is the value achieved in the space-like case if $A$ is maximally entangled with the conditioning system. Hence, in this sense, correlations in time are as strong as entanglement. However, it is an open question whether they can actually be regarded as entanglement in time~\cite{BTCV04,MAP25} (see also~\cite{FJV15,FP22,PF23,HQRY16}) and to what extent they can be used as a resource in information processing tasks. In addition, entanglement is monogamous, i.e., a system can be maximally entangled, and thus have minimal conditional entropy, with only one other system. In the time-like case this is no longer true, as a system has minimal entropy given its future even if it is maximally entangled with another system in space (see also~\cite{BTCV04,MVVRAPGDG20}). It is thus interesting to understand the implications of this, and whether correlations in time satisfy other constraints similar to monogamy.

Several other questions remain open. One may ask which further properties of entropies extend to spacetime, such as the duality between min- and max-entropy~\cite{KRS09,TCR10} and entropic uncertainty relations~\cite{CBTW17}, which for space-like separated systems are closely tied to monogamy.
Finally, information processing tasks generally involve systems at different times. For instance, the output of randomness generation should be independent of any side information in its present and past. It would be interesting to understand whether the analysis of such tasks changes when the notion of independence is defined in terms of the spacetime conditional entropy.

\begin{acknowledgments}
    We thank Lorenzo Sannino for finding issues in the first version of this quantity. The authors acknowledge support from the WEAVE project \emph{Spatio-Temporal Traces of Information} (STRAI). CF and RR acknowledge support from the Swiss National Science Foundation (SNSF), Grant Nos.~2000-1E\_239000, 200021E\_232425, and 20QU-1\_225171, as well as from the ETH Zürich Quantum Center and the Pauli Center of ETH Zürich. RW acknowledges support from the QuantERA project ToDiQT~\smash{\raisebox{-0.2\height}{\includegraphics[height=\baselineskip]{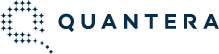}}} and the Austrian Science Fund (FWF), Grant Nos.~10.55776/KIN1283125 and 10.55776/PIN1152626. The research leading to this paper is co-funded by the European Commission~\smash{\raisebox{-0.2\height}{\includegraphics[height=\baselineskip]{Flag_of_Europe.png}}}.

    \textit{Declaration of AI usage:} This project was started in 2024, and its conception, main ideas, and results are the work of the authors. In its final stages, we used Claude Fable 5.1 and Claude Fable 5.2 to check proofs, to test conjectures, to search the literature, to prepare first drafts of some passages and proofs from our notes, and to improve the language. We revised all drafts and verified all statements and proofs ourselves.
\end{acknowledgments}

\appendix
\renewcommand{\theHequation}{\thesection.\arabic{equation}}

\crefalias{section}{appendix}\crefalias{subsection}{subappendix}
\makeatletter\renewcommand{\p@subsection}{\thesection.}\makeatother

%\bibliography{spacetime_entropy_bib}

\clearpage
\onecolumngrid
\begin{center}
    \large\textbf{Appendices}
\end{center}

\section{Preliminaries}
For a finite-dimensional Hilbert space $\cH$, we denote by $\cB(\cH)$ the set of linear operators on $\cH$, by $\mathcal{S}(\cH)$ the set of quantum states, i.e., positive semi-definite operators with unit trace, and by $\mathcal{S}_{\leq}(\cH)$ the set of subnormalised states, i.e., positive semi-definite operators $\rho$ with $0 < \tr \rho \leq 1$. Given $X\in\cB(\cH)$, we write $\trnorm{X} = \tr \sqrt{X^\dagger X}$ for the trace norm, $\hsnorm{X} = \sqrt{\tr (X^\dagger X)}$ for the Hilbert--Schmidt norm and $\opnorm{X}$ for the operator norm. For Hermitian operators, $X \leq Y$ means that $Y - X$ is positive semi-definite. Systems are labelled by capital letters, which we use as subscripts to indicate where an operator acts. We denote by $\tau_A = \id_A / d_A$ the maximally mixed state on the Hilbert space $\cH_A$ of dimension $d_A$, and by $\ket{\Phi}_{A\tilde{A}} = \frac{1}{\sqrt{d_A}} \sum_{i} \ket{i}_A \ket{i}_{\tilde{A}}$ the maximally entangled state on $\cH_A \otimes \cH_{\tilde{A}}$, with $\cH_{\tilde{A}} \cong \cH_A$. For a pure state we write $\Psi = \ketbra{\Psi}$.

\subsection{Weyl operators}

\begin{definition}[Weyl operators]
\label{def:weyl}
Let $\cH$ be a Hilbert space of dimension $d$ with orthonormal basis $\{\ket{j}\}_{j=0}^{d-1}$. The shift and clock operators are defined by
\begin{equation}
  X \ket{j} = \ket{j + 1 \bmod d} , \qquad Z \ket{j} = e^{2 \pi i j / d} \ket{j} ,
\end{equation}
and the Weyl operators are $W_{k} = X^{a} Z^{b}$ for $a, b \in \{0, \dots, d-1\}$, where we label $(a,b)$ by a single index $k$, with $k=0$ for $(a,b)=(0,0)$.
\end{definition}

\begin{lemma}[Weyl basis]
\label{lem:weylbasis}
The Weyl operators $\{W_k\}_{k=0}^{d^2-1}$ of a Hilbert space $\cH$ of dimension $d$ satisfy:
\begin{itemize}
  \item $W_k$ is unitary for all $k = 0, \dots, d^2 - 1$,
  \item $W_0 = \id$ and $\tr W_k = 0$ for all $k > 0$,
  \item $\tr ( W_k^\dagger W_{k'} ) = d  \delta_{k,k'}$.
\end{itemize}
In particular, they form a basis of $\cB(\cH)$, i.e., every $O \in \cB(\cH)$ can be written as
\begin{equation}
\label{eq:weylexpansion}
  O = \sum_{k=0}^{d^2-1} c_k W_k , \quad c_k = \frac{1}{d} \tr ( W_k^\dagger O ) ,\quad \sum_{k=0}^{d^2-1} |c_k|^2 = \frac{1}{d} \tr ( O^\dagger O )  \quad \textup{and} \quad c_0 = \frac{\tr(O)}{d}.
\end{equation}
Hence the trace-zero operators are exactly the ones spanned by
$\{W_k\}_{k \neq 0}$.
\end{lemma}
\begin{proof}
See~\cite[Section~4.1.2]{watrous_2018}.
\end{proof}

The following property shows that averaging over the Weyl operators of a system completely randomises it.

\begin{lemma}[Twirling]
\label{lem:twirl_Weyl}
Let $\{W_k\}_{k=0}^{d_A^2-1}$ be the Weyl operators of $\cH_A$ and let $O_{AB} \in \cB(\cH_A \otimes \cH_B)$. Then,
\begin{equation}
\label{eq:twirling}
  \sum_{k=0}^{d_A^2-1} (W_{k} \otimes \id_{B})  O_{AB}  (W_{k} \otimes \id_{B})^\dagger   = \sum_{k=0}^{d_A^2-1} (W_{k} \otimes \id_{B})^\dagger  O_{AB}  (W_{k} \otimes \id_{B})   = d_A  \id_A \otimes \tr_A ( O_{AB} ) .
\end{equation}
The same holds if $\{W_k\}_k$ is replaced by any set of $d_A^2$ operators satisfying $\tr ( W_k^\dagger W_{k'} ) = d_A \delta_{k,k'}$.
\end{lemma}
\begin{proof}
Let $\{W_k\}_k$ be any set of $d_A^2$ operators with $\tr ( W_k^\dagger W_{k'} ) = d_A \delta_{k,k'}$. Then $\{W_k / \sqrt{d_A}\}_k$ is an orthonormal basis of $\cB(\cH_A)$, and its completeness relation reads, in components,
\begin{equation}
  \sum_k \langle i | W_k | j \rangle   \overline{\langle i' | W_k | j' \rangle} = d_A   \delta_{i,i'} \delta_{j,j'} .
\end{equation}
By linearity it is sufficient to consider $O_{AB} = O_A \otimes O_B$, for which
\begin{equation}
  \langle i | \sum_k W_k   O_A   W_k^\dagger | i' \rangle \otimes O_B  = \sum_{j,j'} \langle j | O_A | j' \rangle  \sum_k \langle i | W_k | j \rangle   \overline{\langle i' | W_k | j' \rangle}\otimes O_B  = d_A   \tr(O_A)   \delta_{i,i'} \otimes O_B = d_A   \tr_A(O_{AB})   \delta_{i,i'},
\end{equation}
i.e., $\sum_k W_k   O_A   W_k^\dagger \otimes O_B  = d_A \id_A \otimes \tr_A(O_{AB})$. The second form follows because $\{W_k^\dagger\}_k$ satisfies the same orthogonality relations.
\end{proof}

We call the map $O_{AB}\mapsto\sum_k(W_k\otimes\id_B)^\dagger O_{AB}(W_k\otimes\id_B)$ the twirl over $A$. By~\Cref{lem:twirl_Weyl}, it does not depend on the choice of the orthogonal basis $\{W_k\}_k$. Its image consists of the operators of the form $\id_A\otimes O_B$, i.e., of the operators that commute with $\cB(\cH_A)\otimes\id_B$, and on these operators the twirl acts as multiplication by $d_A^2$.

Notice that every term in the sum $\sum_k W_k^\dagger  O_{AB}  W_k$ is positive semi-definite if $O_{AB}$ is. Thus, keeping only the term with $k = 0$ gives
\begin{equation}
\label{eq:pinching}
  O_{AB} \leq d_A  \id_A \otimes \tr_A ( O_{AB} ) \quad \text{for all } O_{AB} \geq 0.
\end{equation}

Applying the lemma to the maximally entangled state gives
\begin{equation}
\label{eq:bellbasis}
  \sum_{k=0}^{d_A^2-1} (W_k \otimes \id_{\tilde{A}})  \Phi_{A\tilde{A}}  (W_k \otimes \id_{\tilde{A}})^\dagger  = \id_{A\tilde{A}} ,
\end{equation}
i.e., the states $(W_k \otimes \id_{\tilde{A}}) \ket{\Phi}_{A\tilde{A}}$ form an orthonormal basis of $\cH_A \otimes \cH_{\tilde{A}}$. In particular, a trace-zero Weyl operator maps the maximally entangled state to an orthogonal state.

\subsection{Smooth min- and max-entropies} 

We recall the definitions and the properties of the smooth entropies~\cite{Ren05,KRS09,TCR10,VDTR13,Tom16}.

\begin{definition}[Fidelity and purified distance]
\label{def:fidelity}
Let $\rho, \sigma \in \cS_{\leq}(\cH)$. The fidelity and the generalised fidelity between $\rho$ and $\sigma$ are
\begin{equation}
\label{eq:fidelity}
  F(\rho, \sigma) = \trnorm{\sqrt{\rho} \sqrt{\sigma}} , \quad \bar{F}(\rho, \sigma) = F(\rho, \sigma) + \sqrt{(1 - \tr \rho)(1 - \tr \sigma)} ,
\end{equation}
and the purified distance is
\begin{equation}
  P(\rho, \sigma) = \sqrt{1 - \bar{F}(\rho, \sigma)^2} .
\end{equation}
We write $\rho \approx_\varepsilon \sigma$ if $P(\rho, \sigma) \leq \varepsilon$.
\end{definition}

Notice that $\bar{F}(\rho,\sigma) = F(\rho,\sigma)$ if at least one of the two states is normalised, and that for pure states $F(\Psi, \Psi') = \abs{\braket{\Psi}{\Psi'}}$. We also use the expression for $F(\rho,\sigma)$ in~\Cref{eq:fidelity} if $\sigma$ is a positive semi-definite operator that is not subnormalised, such as $\id_A\otimes\sigma_B$ in the definition of the max-entropy below. The purified distance is a metric on $\cS_{\leq}(\cH)$ and it does not increase under trace non-increasing completely positive maps~\cite{TCR10}. The following lemma relates the fidelity to purifications.

\begin{lemma}[Uhlmann's theorem]
\label{lem:uhlmann}
Let $\rho, \sigma \in \cS(\cH_A)$ with purifications $\ket{\psi} \in \cH_A \otimes \cH_K$ and $\ket{\varphi} \in \cH_A \otimes \cH_{\tilde{K}}$. Then,
\begin{equation}
  F(\rho, \sigma) = \max_{U} \abs{\bra{\varphi} (\id_A \otimes U_{\tilde{K}|K}) \ket{\psi}} ,
\end{equation}
where the maximum ranges over all partial isometries $U_{\tilde{K}|K}$ from $\cH_K$ to $\cH_{\tilde{K}}$. If $d_K \leq d_{\tilde{K}}$, the maximum is achieved by an isometry.
\end{lemma}
\begin{proof}
See~\cite{uhlmann1976transition} and~\cite[Section~3.3]{Tom16}.
\end{proof}

\begin{definition}[Conditional min- and max-entropies]
Let $\rho_{AB}\in\cS_\leq(\cH_{AB})$. The conditional min-entropy of $A$ given $B$ is
\begin{equation}
    H_{\min}(A|B)_\rho = \max_{\sigma_B\in \cS_{\leq}(\cH_B)} \sup\{\lambda \in \mathbb{R} : \rho_{AB}\leq 2^{-\lambda}\id_A\otimes \sigma_B\} ,
\end{equation}
and the conditional max-entropy of $A$ given $B$ is
\begin{equation}
    H_{\max}(A|B)_\rho = \max_{\sigma_B\in \cS_{\leq}(\cH_B)} \log F(\rho_{AB}, \id_A\otimes \sigma_B)^2 .
\end{equation}
\end{definition}

\begin{definition}[Smooth conditional min- and max-entropies]
Let $\rho_{AB}\in\cS_\leq(\cH_{AB})$ and $0 \leq \varepsilon < \sqrt{\tr\rho_{AB}}$. Then,
\begin{equation}
    H^\varepsilon_{\min}(A|B)_\rho = \max_{\tilde{\rho}} H_{\min}(A|B)_{\tilde\rho}
\end{equation}
and
\begin{equation}
    H^\varepsilon_{\max}(A|B)_\rho = \min_{\tilde{\rho}} H_{\max}(A|B)_{\tilde\rho} ,
\end{equation}
where the maximum and the minimum range over all subnormalised states $\tilde\rho_{AB} \in \cS_{\leq}(\cH_{AB})$ with $\tilde\rho_{AB} \approx_\varepsilon \rho_{AB}$ in purified distance.
\end{definition}

When unambiguous we will omit the subscript specifying the state $\rho$ in the entropy measures.
The following lemma contains useful properties of the above entropic quantities.

\begin{lemma}[Properties of the min- and max-entropies]
\label{lem:entropyproperties}
Let $\rho_{AB} \in \cS_{\leq}(\cH_{AB})$. Then:
\begin{enumerate}
  \item (Unitary invariance) For any unitary $V_{\tilde{A}|A}$ from $\cH_A$ to
    $\cH_{\tilde{A}}$, $H_{\min}(\tilde{A}|B)_{V \rho V^\dagger} = H_{\min}(A|B)_\rho$, and the same holds for the smooth min-entropy.
  \item (Bounds) If $\rho_{AB}$ is normalised, $- \log d_A \leq H_{\min}(A|B)_\rho \leq \log d_A$.
  \item (Duality) If $\rho_{ABC}$ is pure, then $H_{\min}(A|B)_\rho = - H_{\max}(A|C)_\rho$.
\end{enumerate}
\end{lemma}
\begin{proof}
For Items~1 and~2 see~\cite[Lemmas~13 and~20]{TCR10}, and also~\cite[Sections~5.3.5 and~6.2]{Tom16}.
Item~3 is shown in~\cite{KRS09} for normalised states. It extends to subnormalised states because $H_{\min}(A|B)_{t\rho}=H_{\min}(A|B)_\rho-\log t$ and $H_{\max}(A|C)_{t\rho}=H_{\max}(A|C)_\rho+\log t$ for $t\in(0,1]$.
\end{proof}

Finally, for a normalised state $\rho_{AB}$, the conditional von Neumann entropy is $H(A|B)_\rho = H(AB)_\rho - H(B)_\rho$ with $H(A)_\rho = - \tr ( \rho_A \log \rho_A )$. The smooth min-entropy per copy converges to it in the limit of many independent copies.

\begin{theorem}[Asymptotic equipartition property (AEP)]
\label{thm:aep}
Let $\rho_{AB} \in \cS(\cH_{AB})$ and $0 < \varepsilon < 1$. Then,
\begin{equation}
  \lim_{n \to \infty} \frac{1}{n} H^{\varepsilon}_{\min}(A^n|B^n)_{\rho^{\otimes n}}  = H(A|B)_\rho.
\end{equation}
\end{theorem}
\begin{proof}
See~\cite[Section~6.4.2]{Tom16}.
\end{proof}

\subsection{Decoupling theorem}
\label{sec:decoupling}
Consider a state $\rho_{AD}$ on $\cH_A \otimes \cH_D$. We say that a subsystem $R$ of $A$ is decoupled from $D$ if $\rho_{RD} = \tau_R \otimes \rho_D$, where $\tau_R = \id_R/d_R$ is the maximally mixed state, i.e., if $R$ looks completely random even to someone who holds $D$. The decoupling theorem~\cite{Dupuis_2014} tells us how large such an $R$ can be: if we choose the subsystem $R$ at random, then it is on average decoupled from $D$, up to a small error, as long as its dimension is not too large compared to the conditional min-entropy of $A$ given $D$. In particular, there exists a choice of $R$ that is decoupled up to this error.

The theorem is formulated for a general map applied to $A$, and it is stated in terms of the conditional collision entropy.

\begin{definition}[Conditional collision entropy]
\label{def:dec:H2}
Let $\rho_{AB} \in \mathcal{S}_{\leq}(\cH_{AB})$. Then,
\begin{equation}
  H_2(A|B)_\rho = \max_{\sigma_B}  -\log \tr\!\left[ \left( (\id_A \otimes \sigma_B^{-1/4}) \rho_{AB}  (\id_A \otimes \sigma_B^{-1/4}) \right)^{2} \right],
\end{equation}
where the maximum ranges over all normalised states $\sigma_B$ whose support contains the support of $\rho_B$, and the inverse is taken on the support of $\sigma_B$.
\end{definition}

The collision entropy satisfies~\cite{Dupuis_2014}
\begin{equation}
\label{eq:dec:H2Hmin}
  H_2(A|B)_\rho \geq H_{\min}(A|B)_\rho .
\end{equation}

\begin{theorem}[One-shot decoupling]
\label{thm:dec:general}
Let $\rho_{AD} \in \mathcal{S}(\cH_{AD})$ and let $\mathcal{T}_{A \to B}$ be a completely positive and trace-preserving map with Choi--Jamiołkowski state $J_{\tilde{A}B} = (\mathrm{id}_{\tilde{A}} \otimes \mathcal{T}_{A\to B})(\Phi_{\tilde{A}A})$, where $\Phi_{\tilde{A}A}$ is the maximally entangled state on $\cH_{\tilde{A}} \otimes \cH_A$ and $\cH_{\tilde{A}} \cong \cH_A$. Then,
\begin{equation}
\label{eq:dec:general}
  \mathbb{E}_U \left\| \mathcal{T}\big( U_A  \rho_{AD}  U_A^\dagger \big) - J_B \otimes \rho_D \right\|_1  \leq 2^{-\frac{1}{2} H_2(A|D)_\rho - \frac{1}{2} H_2(\tilde{A}|B)_J},
\end{equation}
where the expectation is over unitaries $U_A$ on $\cH_A$ distributed according to the Haar measure.
\end{theorem}
\begin{proof}
    See~\cite{Dupuis_2014}.
\end{proof}

The two entropies on the right-hand side have separate roles. The first one, $H_2(A|D)_\rho$, only depends on the state and quantifies how correlated $A$ is with $D$ before the map is applied. The second one, $H_2(\tilde{A}|B)_J$, only depends on the map and quantifies how much of the input it destroys. 

We consider the case where the map is a partial trace. Let $\cH_A \cong \cH_R \otimes \cH_T$ with $d_R d_T = d_A$. A unitary $V_{RT|A}$ from $\cH_A$ to $\cH_R \otimes \cH_T$ defines a subsystem $R$ of $A$ with algebra $\mathcal{A}_R = V^\dagger (\cB(\cH_R) \otimes \id_T) V$. Choosing $V$ at random thus corresponds to choosing a random subsystem of $A$ of dimension $d_R$, and the reduced state on $R$ and $D$ is $\rho_{RD} = \tr_T ( V \rho_{AD} V^\dagger )$.

\begin{corollary}[Decoupling of a random subsystem]
\label{cor:dec:partialtrace}
Let $\rho_{AD} \in \mathcal{S}_{\leq}(\cH_{AD})$ and let $\cH_A \cong \cH_R \otimes \cH_T$. Then,
\begin{equation}
\label{eq:dec:partialtrace}
  \mathbb{E}_V \left\| \tr_T \bigl( V_{RT|A}  \rho_{AD}  V_{RT|A}^\dagger \bigr)- \tau_R \otimes \rho_D \right\|_1 \leq 2^{-\frac{1}{2} \left( H_{\min}(A|D)_\rho + \log d_A - 2 \log d_R \right)},
\end{equation}
where the expectation is over unitaries $V_{RT|A}$ distributed according to the Haar measure.
\end{corollary}
\begin{proof}
    We apply~\Cref{thm:dec:general} to the partial trace over $T$. Its Choi--Jamiołkowski state is $J_{\tilde{A}R}=\Phi_{\tilde{R}R}\otimes\tau_{\tilde{T}}$, so that $J_R=\tau_R$ and, choosing $\sigma_R=\tau_R$ in~\Cref{def:dec:H2}, we have $H_2(\tilde{A}|R)_J\geq\log d_T-\log d_R=\log d_A-2\log d_R$. Together with~\Cref{eq:dec:H2Hmin} for the first entropy, this gives~\Cref{eq:dec:partialtrace} for normalised states. For a subnormalised state $\rho_{AD}=t\hat\rho_{AD}$ with $t=\tr\rho_{AD}\leq1$, the left-hand side scales with $t$ and the right-hand side with $\sqrt{t}\geq t$, so that it is sufficient to apply~\Cref{thm:dec:general} to the normalised state $\hat\rho_{AD}$.
\end{proof}

Since the bound holds for the average over $V$, there exists at least one unitary, which then defines a subsystem $R$, for which it holds. \Cref{cor:dec:partialtrace} tells us that a subsystem $R$ of $A$ can be decoupled from $D$ up to an error $\zeta$ if its dimension satisfies
\begin{equation}
\label{eq:dec:condition}
  2 \log d_R - \log d_A \leq H_{\min}(A|D)_\rho - 2 \log \frac{1}{\zeta} .
\end{equation}
The quantity on the left-hand side has a simple meaning: writing it as $\log d_R - \log d_T$, it is the number of qubits of $A$ that we keep minus the number of qubits that we throw away, and writing it as $\log d_A-\log d_T^2$, it is also the value of the spacetime conditional entropy if the count of~\Cref{eq:count} is $d_T^2$, the number of Weyl operators of the system $T$ that we throw away. In
particular, it is equal to $- \log d_A$ if we keep nothing, and to $\log d_A$ if the full system $A$ is decoupled from $D$, which are the smallest and largest values that the conditional min-entropy can take.

A condition of this form is also necessary.
If $R$ is perfectly decoupled, $\rho_{RD} = \tau_R \otimes \rho_D$, then
\begin{equation}
\label{eq:dec:converse}
  \rho_{RTD} \leq d_T  \id_T \otimes \rho_{RD} = \frac{d_T}{d_R}  \id_{RT} \otimes \rho_D ,
\end{equation}
which, by definition of the min-entropy and its unitary invariance (Item~1 of~\Cref{lem:entropyproperties}), means that $H_{\min}(A|D)_\rho \geq 2 \log d_R - \log d_A$. The largest subsystem of $A$ that is decoupled from $D$ thus characterises the conditional min-entropy of $A$ given $D$, exactly in one direction and up to an error in the other. If we allow for an error also in~\Cref{eq:dec:converse}, the two directions match up to terms of order $\log(1/\zeta)$, with the smooth min-entropy $H^\varepsilon_{\min}(A|D)_\rho$ replacing $H_{\min}(A|D)_\rho$~\cite{Dupuis_2014}. 
This is the mechanism behind state merging protocols~\cite{Horodecki_2005,Abeyesinghe_2009,Dup09}, and it is the intuition behind the space-like reduction of our measure: the test of~\Cref{lemma:lower_bound} plays the role of a Bell measurement on a decoupled subsystem, without requiring that such a subsystem exists.

\section{On the definition of the spacetime conditional entropy}

\subsection{Independence of the purification and projective vs POVM measurements}
\label{sec:indep_purification}
The definition of the spacetime conditional entropy refers to a purification $\ket{\Psi}_{PE}$ of $\rho$ and to POVM elements $\Pi\in\alg{D}^c=\alg{D}'\otimes\cB(\cH_E)$, i.e., operators $0\leq\Pi\leq\id$ which commute with $y\otimes\id_E$ for all $y\in\alg{D}$. We show that the choice of the purification is irrelevant and that one can restrict to projectors if the purifying system is large enough. In what follows, operators $X\in\cB(\cH_P)$ act as the identity on the purifying system.

\begin{lemma}[Independence of the purification]
\label{lem:purification}
    Let $\rho\in\cS(\cH_P)$ with purifications $\ket{\Psi}_{PE}$ and $\ket*{\tilde{\Psi}}_{P\tilde{E}}$, and let $\alg{D}\subseteq\cB(\cH_P)$ be a unital $*$-subalgebra. For every POVM element $\Pi\in\alg{D}'\otimes\cB(\cH_E)$ there exists a POVM element $\tilde{\Pi}\in\alg{D}'\otimes\cB(\cH_{\tilde{E}})$ such that
    \begin{equation}
    \label{eq:same_statistics}
        \bra*{\tilde{\Psi}}X^\dagger\tilde{\Pi}X\ket*{\tilde{\Psi}}=\bra{\Psi}X^\dagger\Pi X\ket{\Psi}\qquad\forall X\in\cB(\cH_P).
    \end{equation}
    If $\cH_{\tilde{E}}=\cH_E\otimes\cH_F$ with $F$ a qubit and $\ket*{\tilde{\Psi}}=\ket{\Psi}_{PE}\otimes\ket{0}_F$, then $\tilde{\Pi}$ can be chosen to be a projector.
\end{lemma}
\begin{proof}
    Since both states are purifications of $\rho$, there exists a partial isometry $V$ from $\cH_E$ to $\cH_{\tilde{E}}$ such that $(\id_P\otimes V)\ket{\Psi}=\ket*{\tilde{\Psi}}$ and $(\id_P\otimes V^\dagger)\ket*{\tilde{\Psi}}=\ket{\Psi}$. Let
    \begin{equation}
        \tilde{\Pi}=(\id_P\otimes V)\Pi(\id_P\otimes V^\dagger).
    \end{equation}
    Then $0\leq\tilde{\Pi}\leq\id_P\otimes VV^\dagger\leq\id$, so that $\tilde{\Pi}$ is a POVM element. Every operator of the form $Y\otimes\id$ with $Y\in\cB(\cH_P)$ commutes with $\id_P\otimes V$ and with $\id_P\otimes V^\dagger$. For $Y\in\alg{D}$ it also commutes with $\Pi$, hence with $\tilde{\Pi}$, i.e., $\tilde{\Pi}\in\alg{D}'\otimes\cB(\cH_{\tilde{E}})$. Thus, for $X\in\cB(\cH_P)$ we have
    \begin{equation}
        \bra*{\tilde{\Psi}}X^\dagger\tilde{\Pi}X\ket*{\tilde{\Psi}}=\bra*{\tilde{\Psi}}(\id_P\otimes V)X^\dagger\Pi X(\id_P\otimes V^\dagger)\ket*{\tilde{\Psi}}=\bra{\Psi}X^\dagger\Pi X\ket{\Psi}.
    \end{equation}

    For the second statement, let $\Sigma=\sqrt{\Pi(\id-\Pi)}$ and
    \begin{equation}
        \tilde{\Pi}=\Pi\otimes\ketbra{0}_F+\Sigma\otimes\left(\ketbra{0}{1}_F+\ketbra{1}{0}_F\right)+(\id-\Pi)\otimes\ketbra{1}_F.
    \end{equation}
    This operator is Hermitian, and since $\Pi$, $\id-\Pi$ and $\Sigma$ commute and $\Sigma^2=\Pi(\id-\Pi)$,
    \begin{equation}
        \tilde{\Pi}^2=\left(\Pi^2+\Sigma^2\right)\otimes\ketbra{0}_F+\Sigma\otimes\left(\ketbra{0}{1}_F+\ketbra{1}{0}_F\right)+\left(\Sigma^2+(\id-\Pi)^2\right)\otimes\ketbra{1}_F=\tilde{\Pi},
    \end{equation}
    so that $\tilde{\Pi}$ is a projector. The operators $\id-\Pi$ and $\Sigma$ are functions of $\Pi$ and therefore commute with everything that commutes with $\Pi$. Hence $\tilde{\Pi}\in\alg{D}'\otimes\cB(\cH_E\otimes\cH_F)$. Finally, $(\id\otimes\bra{0}_F)\tilde{\Pi}(\id\otimes\ket{0}_F)=\Pi$, and since $X$ does not act on $F$ this implies \Cref{eq:same_statistics}.
\end{proof}

Taking $X=\id$ and $X=W_k$ in \Cref{eq:same_statistics} immediately implies that the two measurements have the same false positives and the same count, $\alpha(\tilde{\Pi})=\alpha(\Pi)$ and $N(\tilde{\Pi})=N(\Pi)$. Thus, we obtain the following.

\begin{corollary}
\label{cor:purification}
    The minimum of $N(\Pi)$ over the POVM elements $\Pi\in\alg{D}^c$ with $\alpha(\Pi)\leq\alpha$ does not depend on the purification of $\rho$, and neither does $\Hst{A}{D}^{\alpha}_\rho$. Moreover, for a suitable purification, which is the same for all $A$, $\alg{D}$ and $\alpha$, the minimisation can be restricted to projectors $\Pi$.
\end{corollary}
\begin{proof}
    The first statement is \Cref{lem:purification}. For the second, every projector is a POVM element, so the restriction cannot increase the entropy, and by the first statement the entropy for POVM elements is the same for $E$ and for $E\otimes F$. Conversely, by \Cref{lem:purification} every POVM element for the purification with $E$ can be replaced by a projector with the same false positives and the same count for the purification of the form $E\otimes F$, with $E$ purifying $\rho$ and $F$ a qubit in the state $\ket{0}$. This purification is the same for all $A$, $\alg{D}$ and $\alpha$, since \Cref{lem:purification} holds for every algebra $\alg{D}$ and \Cref{eq:same_statistics} for every $X\in\cB(\cH_P)$.
\end{proof}

Notice also that the minimum in~\Cref{def:conditional_entropy} is achieved. For a fixed purification, the POVM elements $\Pi\in\alg{D}^c$ with $\alpha(\Pi)\leq\alpha$ form a compact set, since it is closed and bounded in a finite-dimensional space, and this set contains the identity. The count $N$ is continuous on it, because its denominator satisfies $\bra{\Psi}\Pi\ket{\Psi}\geq1-\alpha>0$.

\subsection{Properties of the count}
\label{sec:false_negatives}
Let $W_0=\id,W_1,\dots,W_{d_A^2-1}$ be the Weyl operators of $A$. The count of a test $\Pi\in\alg{D}^c$ is
\begin{equation}
\label{eq:beta_count}
    N(\Pi)=\frac{1}{1-\alpha(\Pi)}\bra{\Psi}\sum_{k=0}^{d_A^2-1}W_k^\dagger\Pi W_k\ket{\Psi}.
\end{equation}
By~\Cref{lem:twirl_Weyl}, the twirl $\sum_kW_k^\dagger\Pi W_k=d_A\id_A\otimes\tr_A\Pi$ is the same for any orthogonal basis of unitaries of $\alg{A}$. The count can therefore be evaluated in any such basis which contains the identity. We use this in the proofs of~\Cref{eq:chain_rule,prop:chain_max,prop:many_copies}, where the Weyl operators of a composite system are replaced by products of Weyl operators of its parts. Moreover, the twirl is $d_A^2$ times the average of $U^\dagger\Pi U$ over Haar-random unitaries $U$ on $A$, so that $N(\Pi)/d_A^2$ is the probability of passing the test after such a unitary, relative to the undisturbed case.

The count also controls every single disturbance, not only the Weyl operators. A trace-zero unitary $W\in\alg{A}$ can be written as $W=\sum_{k\neq0}c_kW_k$ with $\sum_{k\neq0}\abs{c_k}^2=1$, and by the triangle and Cauchy--Schwarz inequalities
\begin{equation}
    \bra{\Psi}W^\dagger\Pi W\ket{\Psi}\leq\sum_{k\neq0}\bra{\Psi}W_k^\dagger\Pi W_k\ket{\Psi}=(N(\Pi)-1)(1-\alpha(\Pi)).
\end{equation}
Thus $N(\Pi)-1$ bounds the probability, relative to the undisturbed case, that any trace-zero unitary on $A$ passes the test.

\subsection{Characterisation of perfect success}
\label{sec:perfect_success_char}

When two subsystems $R$ and $D$ are space-like separated, the state $\rho$ restricted to $\alg{R}\vee\alg{D}\cong\cB(\cH_R\otimes\cH_D)$ defines a reduced density operator $\rho_{RD}$, which contains all the correlations between $R$ and $D$. When they are not, there is no joint density operator, but the correlators $\tr(\rho X Y)$ for $X\in\alg{R}$ and $Y\in\alg{D}$ still define a linear functional on $\cB(\cH_R)\otimes\cB(\cH_D)$, and hence an operator.

\begin{definition}[Spacetime operator]
\label{def:omega}
    Let $R$ and $D$ be subsystems of $\cH_P$ with algebras $\alg{R}$ and $\alg{D}$ and fixed $*$\nobreakdash-isomorphisms $\varphi_R:\cB(\cH_R)\to\alg{R}$ and $\varphi_D:\cB(\cH_D)\to\alg{D}$. The spacetime operator $\Omega_{RD}$ is the unique operator on $\cH_R\otimes\cH_D$ such that
    \begin{equation}
    \label{eq:omega_def}
        \tr\bigl[\Omega_{RD}(x\otimes y)\bigr] = \tr\bigl[\rho\varphi_R(x)\varphi_D(y)\bigr]\qquad\forall x\in\cB(\cH_R),\ y\in\cB(\cH_D).
    \end{equation}
    For a single subsystem, $\Omega_D$ is defined by $\tr[\Omega_Dy]=\tr[\rho\varphi_D(y)]$ for all $y\in\cB(\cH_D)$.
\end{definition}

Existence and uniqueness follow from the fact that the right-hand side is a linear functional on $\cB(\cH_R\otimes\cH_D)$ and that $(X,Y)\mapsto\tr(XY)$ is a non-degenerate bilinear form. A different choice of the $*$-isomorphisms $\varphi_R$ and $\varphi_D$ changes $\Omega_{RD}$ by a conjugation with local unitaries~\cite{bratteli_1987}. However, none of the statements below depends on this choice. The operator $\Omega_{RD}$ is closely related to the operators studied as states over time and spacetime density matrices~\cite{LS13,FJV15,FP22,PF23,MAP25}.

\begin{lemma}[Basic properties of $\Omega$]
\label{lem:omega_facts}
    The spacetime operator of~\Cref{def:omega} satisfies the following properties:
    \begin{enumerate}
        \item $\tr\Omega_{RD}=1$ and $\tr_R\Omega_{RD}=\Omega_D$. Moreover, $\Omega_D=\rho_D$, where $\rho_D$ is the reduced state of $\rho$ on $\alg{D}$, implying that $\Omega_D\geq0$. The same holds with the roles of $R$ and $D$ exchanged.
        \item If $[\alg{R},\alg{D}]=0$, then $\alg{R}\vee\alg{D}$ is a subsystem of dimension $d_Rd_D$ and $\Omega_{RD}=\rho_{RD}$ is its reduced state.
        \item $\Omega_{DR}=\mathcal{F}\Omega_{RD}^\dagger\mathcal{F}$, where $\mathcal{F}$ is the swap of $\cH_R$ and $\cH_D$. In particular, $\Omega_{RD}$ is Hermitian if and only if the two orderings coincide.
    \end{enumerate}
\end{lemma}
\begin{proof}
    \textit{1.} Let $y\in\cB(\cH_D)$. By the definition of the partial trace and of the spacetime operator with $x=\id$,
    \begin{equation}
        \tr\bigl[(\tr_R\Omega_{RD})y\bigr]=\tr\bigl[\Omega_{RD}(\id\otimes y)\bigr]=\tr\bigl[\rho\varphi_R(\id)\varphi_D(y)\bigr]=\tr\bigl[\rho\varphi_D(y)\bigr],
    \end{equation}
    where the last step uses that $\varphi_R$ is unital, $\varphi_R(\id)=\id_P$. This is the condition which defines $\Omega_D$, and since this operator is unique, it is equal to $\tr_R\Omega_{RD}$. Tracing out both subsystems gives $\tr\Omega_{RD}=\tr\rho=1$. Finally, $\tr[\Omega_Dy]=\tr[\rho\varphi_D(y)]$ for all $y\in\cB(\cH_D)$ is the definition of the reduced state $\rho_D$ of $\rho$ on $\alg{D}$, and hence $\Omega_D=\rho_D\geq0$. The argument with $y=\id$ gives the statements for $R$.

    \textit{2.} The map $x\otimes y\mapsto\varphi_R(x)\varphi_D(y)$ is well defined and a unital $*$-homomorphism because the algebras commute. Its domain $\cB(\cH_R\otimes\cH_D)$ is simple, so its kernel is trivial, and the image is $\alg{R}\vee\alg{D}$. The reduced state of $\rho$ on this algebra is, by definition, the operator satisfying~\Cref{eq:omega_def}.

    \textit{3.} We have
    \begin{equation}
        \begin{split}
            \tr[\Omega_{DR}(y\otimes x)] &= \tr[\rho\varphi_D(y)\varphi_R(x)] = \overline{\tr[\rho\varphi_R(x^\dagger)\varphi_D(y^\dagger)]} \\
            &= \overline{\tr[\Omega_{RD}(x^\dagger\otimes y^\dagger)]} = \tr[\Omega_{RD}^\dagger(x\otimes y)] = \tr[\mathcal{F}\Omega_{RD}^\dagger\mathcal{F}(y\otimes x)].
        \end{split}
    \end{equation}
\end{proof}
In general $\Omega_{RD}$ is neither Hermitian nor positive, and its trace norm may exceed one.

We say that Bob succeeds perfectly for a subsystem $R$ of $A$ if he can detect every disturbance of $R$ with certainty and without false positives, i.e., if there exists $\Pi\in\alg{D}^c$ with $\alpha(\Pi)=0$ and $\bra{\Psi}W_k^\dagger\Pi W_k\ket{\Psi}=0$ for all non-trivial Weyl operators $W_k$ of $R$.

\begin{theorem}[Perfect success characterisation]
\label{thm:success}
    Consider a state $\rho\in\cS(\cH_P)$ with purification $\Psi_{PE}$, a subsystem $R$ of $A$ with algebra $\alg{R}$ and a unital $*$-subalgebra $\alg{D}\subseteq\cB(\cH_P)$. Bob succeeds perfectly for $R$ if and only if $R$ is maximally mixed and its correlators with $D$ factorise, i.e.,
    \begin{equation}
    \label{eq:algebraic_succ}
        \tr[\rho XY] = \frac{\tr(X)}{d_R}\tr[\rho Y]\qquad\forall X\in\alg{R},\ Y\in\alg{D},
    \end{equation}
    or, equivalently, the same condition with $XY$ replaced by $YX$. If $D$ is a subsystem, this is the case if and only if
    \begin{equation}
    \label{eq:omega_succ}
        \Omega_{RD} = \tau_R\otimes\Omega_D.
    \end{equation}
\end{theorem}
\begin{proof}
    Let us first show that the two orderings in~\Cref{eq:algebraic_succ} are equivalent. Taking the complex conjugate gives
    \begin{equation}
        \tr[\rho Y^\dagger X^\dagger] = \frac{\tr(X^\dagger)}{d_R}\tr[\rho Y^\dagger].
    \end{equation}
    Since both algebras are closed under adjoints, the equivalence follows.

    Assume now that Bob succeeds perfectly for $R$, and let $\Pi\in\alg{D}^c$ be his measurement, i.e., $\alpha(\Pi)=0$ and $\bra{\Psi}W_k^\dagger\Pi W_k\ket{\Psi}=0$ for all non-trivial Weyl operators $W_k$ of $R$. By~\Cref{lem:purification} we can take $\Pi$ to be a projector. Then $\alpha(\Pi)=0$ implies $\Pi\ket{\Psi}=\ket{\Psi}$, and $\bra{\Psi}W_k^\dagger\Pi W_k\ket{\Psi}=\norm{\Pi W_k\ket{\Psi}}^2=0$ implies $\Pi W_k\ket{\Psi}=0$. As $\Pi$ commutes with $\alg{D}$, for all $Y\in\alg{D}$ and all $k\neq0$
    \begin{equation}
        \tr[\rho YW_k] = \bra{\Psi}YW_k\ket{\Psi} = \bra{\Psi}\Pi YW_k\ket{\Psi} = \bra{\Psi}Y\Pi W_k\ket{\Psi} = 0.
    \end{equation}
    By linearity, $\tr[\rho YX_0]=0$ for every trace-zero $X_0\in\alg{R}$, as these are spanned by the trace-zero Weyl operators. Writing an arbitrary $X\in\alg{R}$ as
    \begin{equation}
        X = \frac{\tr(X)}{d_R}\id + X_0
    \end{equation}
    with $\tr(X_0)=0$ gives~\Cref{eq:algebraic_succ} in the ordering $YX$.

    Conversely, assume that~\Cref{eq:algebraic_succ} holds. Consider the subspace $\tilde{\cH}=\alg{D}\ket{\Psi}=\{Y\ket{\Psi}:Y\in\alg{D}\}\subseteq\cH_P\otimes\cH_E$ and let $\Pi$ be the projector onto it. The subspace is invariant under $\alg{D}$, so $\Pi$ commutes with every $Y\in\alg{D}$, i.e., $\Pi\in\alg{D}'\otimes\cB(\cH_E)=\alg{D}^c$. Since $\id\in\alg{D}$, we have $\Pi\ket{\Psi}=\ket{\Psi}$ and thus $\alpha(\Pi)=0$. For a non-trivial Weyl operator $W_k$ of $R$ and $Y\in\alg{D}$, \Cref{eq:algebraic_succ} in the ordering $YX$ gives
    \begin{equation}
        \bra{\Psi}YW_k\ket{\Psi} = \tr[\rho YW_k] = \frac{\tr(W_k)}{d_R}\tr[\rho Y] = 0,
    \end{equation}
    so $W_k\ket{\Psi}$ is orthogonal to $Y^\dagger\ket{\Psi}$ for all $Y\in\alg{D}$, i.e., to $\tilde{\cH}$. Hence $\Pi W_k\ket{\Psi}=0$, which is $\bra{\Psi}W_k^\dagger\Pi W_k\ket{\Psi}=0$, and Bob succeeds perfectly for $R$.

    Finally, let $D$ be a subsystem. By~\Cref{def:omega,lem:omega_facts}, for $X\in\cB(\cH_R)$ and $Y\in\cB(\cH_D)$,
    \begin{equation}
        \tr[\Omega_{RD}(X\otimes Y)] = \tr[\rho\varphi_R(X)\varphi_D(Y)],\qquad \tr[(\tau_R\otimes\Omega_D)(X\otimes Y)] = \frac{\tr(X)}{d_R}\tr[\rho\varphi_D(Y)].
    \end{equation}
    The products $X\otimes Y$ span $\cB(\cH_R\otimes\cH_D)$, so~\Cref{eq:omega_succ} holds if and only if~\Cref{eq:algebraic_succ} does.
\end{proof}
The proof shows that, whenever Bob can succeed perfectly, he can do so by projecting onto the subspace generated by acting on $\ket{\Psi}$ with observables of $D$. \Cref{eq:algebraic_succ} is linear in $\rho$ and only involves two-point correlators between $R$ and $D$. It is meaningful for an arbitrary unital $*$-algebra $\alg{D}$, which is the generality in which the spacetime conditional entropy is defined. \Cref{eq:omega_succ} requires $D$ to be a subsystem, since $\Omega_{RD}$ is only defined in this case. It is the usual decoupling condition $\rho_{RD}=\tau_R\otimes\rho_D$~\cite{Dupuis_2014}, with the state replaced by the spacetime operator, and it reduces to it when $R$ and $D$ are space-like separated (\Cref{lem:omega_facts}).

\section{Reduction to the space-like case}
\label{sec:space-like_red}
In this section we verify that if $A$ and $D$ are space-like separated, i.e., $[\alg{A},\alg{D}]=0$, then our spacetime conditional entropy reduces to well-known entropic measures. 

\begin{lemma}[Upper bound]
\label{lemma:upper_bound}
    Let $[\alg{A},\alg{D}]=0$. Then, for all $\alpha\in[0,1)$ and $\gamma >0$ such that $2\alpha+4\sqrt{\gamma}<1$,
    \begin{equation}
        \Hst{A}{D}^{\alpha} \leq H^{\varepsilon}_{\min} (A|D) +\log \frac{1}{\gamma}
    \end{equation}
    for $\varepsilon=\sqrt{2\alpha+4\sqrt{\gamma}}$.
\end{lemma}
\begin{proof}
    Let us consider a test $\Pi\in\alg{D}^c$ satisfying $\alpha(\Pi)\leq \alpha$. Since $A$ and $D$ are space-like separated, the Hilbert space factorises as $\cH_P\cong\cH_A\otimes\cH_D\otimes\cH_H$, and the purification of $\rho$ is $\ket{\Psi}\in\cH_P\otimes\cH_E\cong\cH_{A}\otimes\cH_K\otimes\cH_D$, where $K$ includes the remaining degrees of freedom $H$ and the purifying system $E$, and $\Pi$ acts on $AK$.

    Our goal is to show that for every such test $\Pi$,
    \begin{equation}
    \label{eq:objective}
        H_{\min}^\varepsilon(A|D)_\rho \geq \log d_A-\log N(\Pi)-\log \frac{1}{\gamma}.
    \end{equation}
    The result then follows by taking the minimum of $N(\Pi)$ over all such tests.

    Let us first give an intuition of how the proof works. We first show in \textbf{(Step 1)} that the test $\Pi$ can be used in a hypothesis-testing scenario where we want to distinguish between $\Psi_{AKD}$ and $\tau_{A}\otimes \Psi_{KD}$ and link the errors of this case to $\alpha(\Pi)$ and $N(\Pi)$. Then in \textbf{(Step 2)}, we construct a state $\Psi'_{AKD}$, which is close to $\Psi$ in purified distance (and thus is allowed in the optimisations of smooth min- and max-entropies) and in \textbf{(Step 3)} we show that $\Psi'_{AKD}$, the state after a modified test $\Pi'$ has accepted, has small max-entropy $H_{\max}(A|K)_{\Psi'}$, thus implying that it has large min-entropy $H_{\min}(A|D)_{\Psi'}$ \textbf{(Step 4)}.

    \textbf{Step 1:} By~\Cref{lem:twirl_Weyl}, twirling $\Pi$ with the Weyl operators gives $\sum_k W_k^\dagger \Pi W_k = d_A \id_A \otimes \tr_A \Pi$. Thus, taking the expectation with the state $\Psi_{AKD}$ gives:
    \begin{equation}
        N(\Pi)(1-\alpha(\Pi))= \bra{\Psi}\sum_k W_k^\dagger \Pi W_k\ket{\Psi} =d_A \tr(\Psi_K \tr_A \Pi) = d_A^2 \tr[(\tau_A\otimes \Psi_K) \Pi].
    \end{equation}
    Thus, for our choice of $\Pi$, we have:
    \begin{equation}
    \label{eq:bound1}
        \tr(\Pi\Psi_{AK}) \geq 1-\alpha, \quad \tr(\tr_{A} \Pi \Psi_K)\leq \frac{N(\Pi)}{d_A}.
    \end{equation}
    The second implies that $\tr_{A} \Pi$ is bounded on average over $\Psi_K$. However, we will need the bound to hold at the operator level. Hence we now consider a different test $\Pi'$ for which an operator bound can be derived.

    \textbf{Step 2:} Consider the spectral decomposition of $\tr_{A} \Pi = \sum_i \lambda_i \ketbra{i}_K$ (recall that $\Pi$ is a POVM element, and thus Hermitian and positive semi-definite), and for $\mu > 0$ define the projector on $K$, $P_\mu = \sum_{i:\lambda_i\leq \mu} \ketbra{i}_K$. We define the test $\Pi_{\mu}=(\id_{A}\otimes P_\mu) \Pi (\id_{A}\otimes P_\mu)$. It holds $0\leq \Pi_\mu \leq \id$ and $\tr_{A}(\Pi_\mu) = P_{\mu} \tr_{A}(\Pi) P_{\mu} \leq \mu \id_K   $ by construction of $P_\mu$. Furthermore, let us introduce the subnormalised state $\ket{\Psi^\mu}_{AKD} = \sqrt{\Pi_{\mu}} \ket{\Psi}_{AKD}$ and prove that this is close to $\Psi$ in purified distance.

    Recalling that $\Psi$ is a normalised state, we have $\bar{F}(\Psi^\mu, \Psi) = F(\Psi^\mu, \Psi)$. For pure states, the fidelity gives $F(\Psi^\mu, \Psi) = \lvert\braket{\Psi}{\Psi^\mu}\rvert$, and thus $P(\Psi^\mu,\Psi) = \sqrt{1- \lvert\braket{\Psi}{\Psi^\mu}\rvert^2}$.
    We have:
    \begin{equation}
        \braket{\Psi}{\Psi^\mu} = \bra{\Psi}\sqrt{\Pi_\mu}\ket{\Psi}\geq \bra{\Psi}\Pi_\mu\ket{\Psi} = \bra{\Psi}P_\mu \Pi P_\mu\ket{\Psi} = \norm{\sqrt{\Pi}P_\mu\ket{\Psi}}^2,
    \end{equation}
    and for the last term
    \begin{equation}
        \norm{\sqrt{\Pi}P_\mu\ket{\Psi}} \geq \norm{\sqrt{\Pi}\ket{\Psi}}-\norm{\sqrt{\Pi}(\id-P_\mu)\ket{\Psi}} \geq \norm{\sqrt{\Pi}\ket{\Psi}}-\norm{(\id-P_\mu)\ket{\Psi}}, 
    \end{equation}
    where we used that $0\leq\sqrt{\Pi}\leq \id$. Now we can use~\Cref{eq:bound1} to bound the second term above:
    \begin{equation}
        \norm{(\id-P_\mu)\ket{\Psi}}^2 = \bra{\Psi} (\id-P_\mu) \ket{\Psi} = \tr[(\id-P_\mu)\Psi_{K}] \leq \frac{1}{\mu} \tr[\tr_{A} \Pi\Psi_{K}] \leq \frac{N(\Pi)}{\mu d_A},
    \end{equation}
    where we used that $P_\mu$ only acts on $K$ and the first inequality follows by direct calculation:
    \begin{equation}
        \mu (\id - P_\mu) =  \mu \left(\sum_i \ketbra{i} - \sum_{i: \lambda_i\leq \mu} \ketbra{i}\right) = \mu \sum_{i: \lambda_i > \mu} \ketbra{i}  \leq \sum_{i: \lambda_i > \mu} \lambda_i \ketbra{i} \leq  \sum_{i} \lambda_i \ketbra{i} = \tr_{A} \Pi,
    \end{equation}
    where we used that $\lambda_i\geq 0$.

    From now on, let us choose $\mu$ such that $\frac{N(\Pi)}{\mu d_A} = \gamma$, as this will be the relevant choice of $\mu$, and for this choice let us denote $P_\mu = P'$, $\Pi_\mu = \Pi'$ and $\Psi^\mu = \Psi'$.

    Thus, we have:
    \begin{equation}
        \norm{\sqrt{\Pi}P'\ket{\Psi}} \geq \norm{\sqrt{\Pi}\ket{\Psi}}-\norm{(\id-P')\ket{\Psi}} \geq \norm{\sqrt{\Pi}\ket{\Psi}} - \sqrt{\gamma}\geq \sqrt{1-\alpha} - \sqrt{\gamma}
    \end{equation}
    since $\lVert\sqrt{\Pi}\ket{\Psi}\rVert = \sqrt{\bra{\Psi}\Pi\ket{\Psi}}=\sqrt{1-\alpha(\Pi)}$. For the inner product between the states we get:
    \begin{equation}
        \braket{\Psi}{\Psi'} \geq \norm{\sqrt{\Pi}P'\ket{\Psi}}^2 \geq \left(\sqrt{1-\alpha} - \sqrt{\gamma}\right)^2 \geq 1-\alpha -2\sqrt{\gamma}.
    \end{equation}
    Here we used that $\sqrt{1-\alpha}\geq\sqrt{\gamma}$ and $1-\alpha-2\sqrt{\gamma}\geq0$, which both follow from the assumption $2\alpha+4\sqrt{\gamma}<1$. Finally, we get
    \begin{equation}
        P(\Psi,\Psi') = \sqrt{1-F(\Psi,\Psi')^2}\leq \sqrt{1-(1-\alpha -2\sqrt{\gamma})^2} \leq \sqrt{2\alpha+4\sqrt{\gamma}} = \varepsilon,
    \end{equation}
    showing that the two states are close in purified distance, and therefore implying that
    \begin{equation}
        H^\varepsilon_{\min}(A|D)_{\rho} \geq  H_{\min}(A|D)_{\Psi'}
    \end{equation}
    since $\Psi'$ is in the feasible set of the maximisation in the definition of the smooth min-entropy. 
    Hence, bounding the min-entropy of $\Psi'$ is sufficient to derive~\Cref{eq:objective}. 

    \textbf{Step 3:} With this goal in mind, let us first consider the max-entropy 
    \begin{equation}
        H_{\max}(A|K)_{\Psi'} = \max_{\sigma_K} \log F(\Psi'_{AK}, \id_{A}\otimes \sigma_K)^2.
    \end{equation}
    Since $\Pi'$ acts on $AK$ only, we have $\Psi'_{AK} = \sqrt{\Pi'}\Psi_{AK} \sqrt{\Pi'} = \sqrt{\Pi'}\sqrt{\Psi_{AK}}\sqrt{\Psi_{AK}} \sqrt{\Pi'}$. Hence, by the polar decomposition we have $\sqrt{\Psi'_{AK}} = V^\dagger \sqrt{\Psi_{AK}} \sqrt{\Pi'}$ for an isometry $V$. Thus, for all $\sigma_K$ we have
    \begin{equation}
    \begin{split}
        F(\Psi'_{AK}, \id_{A}\otimes \sigma_K)^2 &= \trnorm{\sqrt{\Psi'_{AK}}\sqrt{\id\otimes \sigma_K}}^2\\
        &= \trnorm{V^\dagger\sqrt{\Psi_{AK}}\sqrt{\Pi'}\sqrt{\id\otimes \sigma_K}}^2\\
        &\leq \opnorm{V^\dagger}^2\trnorm{\sqrt{\Psi_{AK}}\sqrt{\Pi'}\sqrt{\id\otimes \sigma_K}}^2\\
        &\leq \tr \Psi_{AK} \tr[\Pi' (\id_{A}\otimes \sigma_K)] = \tr[\tr_{A} \Pi' \sigma_K] \leq \mu,
    \end{split}
    \end{equation}
where we used Hölder's inequality $\trnorm{XY}\leq \norm{X}_2 \norm{Y}_2$ with $X=\sqrt{\Psi_{AK}}$ and $Y=\sqrt{\Pi'}\sqrt{\id\otimes \sigma_K}$, for which $\norm{X}_2^2 = \tr\Psi_{AK}=1$ and $\norm{Y}_2^2 = \tr(Y^\dagger Y) = \tr[\Pi' (\id_{A}\otimes \sigma_K)]$, and for the last step that $\tr_{A}(\Pi_\mu)\leq \mu \id_K$ (see under Step 2). Thus, we have $H_{\max}(A|K)_{\Psi'} \leq \log \mu =- \log d_A +\log N(\Pi) + \log\frac{1}{\gamma}$.

\textbf{Step 4:} Since the state $\Psi'_{AKD}$ is pure, by duality~(\Cref{lem:entropyproperties}) we have
\begin{equation}
    H_{\min}(A|D)_{\Psi'}=- H_{\max}(A|K)_{\Psi'} \geq \log d_A -\log N(\Pi) - \log\frac{1}{\gamma}.
\end{equation}
By the argument above, recalling that $\Psi'$ is a feasible point for the relevant maximisation with $\varepsilon=\sqrt{2\alpha+4\sqrt{\gamma}}$, we have
\begin{equation}
\begin{split}
    H^\varepsilon_{\min}(A|D)_{\rho} &\geq H_{\min}(A|D)_{\Psi'}\\
    &\geq \log d_A-\log N(\Pi) - \log\frac{1}{\gamma} = \Hst{A}{D}^{\alpha} - \log\frac{1}{\gamma},
\end{split}
\end{equation}
where in the last equality we assume that the initial choice of $\Pi$ was a minimiser in the definition of $\Hst{A}{D}^{\alpha}$.
\end{proof}

\begin{lemma}[Lower bound]
\label{lemma:lower_bound}
    Let $[\alg{A},\alg{D}]=0$, $\varepsilon\geq0$ and $\eta>0$ with $\delta=\eta+\varepsilon<1$. Then,
    \begin{equation}
        \Hst{A}{D}^{\delta}_\rho \geq H_{\min}^\varepsilon(A|D)_\rho - \log\frac{1}{\eta}-\log\frac{1}{1-\delta}.
    \end{equation}
\end{lemma}
\begin{proof}
    Since $A$ and $D$ are space-like separated, the Hilbert space factorises as $\cH_P\cong\cH_A\otimes\cH_D\otimes\cH_H$, and the purification of $\rho$ is $\ket{\Psi}\in\cH_A\otimes\cH_K\otimes\cH_D$, where $K$ includes the remaining degrees of freedom $H$ and the purifying system $E$. The tests which commute with all observables of $D$ are then the POVM elements $\Pi$ on $AK$. By~\Cref{lem:twirl_Weyl}, twirling such a test with the Weyl operators of $A$ gives $\sum_k W_k^\dagger\Pi W_k=d_A\id_A\otimes\tr_A\Pi$, so that its count is
    \begin{equation}
    \label{eq:count_spacelike}
        N(\Pi)=\frac{d_A\tr[\Pi(\id_A\otimes\Psi_K)]}{1-\alpha(\Pi)}.
    \end{equation}
    Our goal is thus to construct a test which accepts $\Psi_{AK}$ with probability at least $1-\delta$, but for which $\tr[\Pi(\id_A\otimes\Psi_K)]$ is small. For $\varepsilon=0$, a similar bound, $\Hst{A}{D}^{\eta}_\rho\geq H_{\min}(A|D)_\rho-2\log\frac{1}{\eta}$, follows from~\cite[Proposition~4.2]{DKFRR13}, \Cref{eq:hyp_test_identity} and duality~(\Cref{lem:entropyproperties}). 

    Let us first translate the min-entropy of $A$ given $D$ into a statement on $AK$. Since $\Psi_{AKD}$ is pure, the duality between the smooth min- and max-entropies~\cite{TCR10} gives $H_{\max}^\varepsilon(A|K)_\Psi=-H_{\min}^\varepsilon(A|D)_\rho$. Let $\tilde\rho_{AK}$ be the optimal state in the smoothing of the max-entropy, i.e., $\tilde\rho_{AK}$ is subnormalised and satisfies $P(\tilde\rho_{AK},\Psi_{AK})\leq\varepsilon$ and $H_{\max}(A|K)_{\tilde\rho}=-H_{\min}^\varepsilon(A|D)_\rho$. The max-entropy is defined as a maximum over $\sigma_K$, and $\Psi_K$ is one possible choice. Hence,
    \begin{equation}
    \label{eq:overlap_small}
        \tr\Bigl[\tilde\rho_{AK}^{1/2}(\id_A\otimes\Psi_K)^{1/2}\Bigr]\leq\norm{\tilde\rho_{AK}^{1/2}(\id_A\otimes\Psi_K)^{1/2}}_1=F(\tilde\rho_{AK},\id_A\otimes\Psi_K)\leq2^{-\frac{1}{2}H_{\min}^\varepsilon(A|D)_\rho},
    \end{equation}
    where the first inequality holds because the trace of an operator is at most its trace norm. In other words, if the min-entropy is large, then $\tilde\rho_{AK}$ and $\id_A\otimes\Psi_K$ have small overlap, and operators with small overlap can be distinguished well.

    To construct the test, let $\mu>0$ and let $\Pi$ be the projector onto the positive part of $\tilde\rho_{AK}-\mu\id_A\otimes\Psi_K$. By construction, $\Pi$ commutes with this operator, which is positive on the support of $\Pi$ and negative on its complement, so that
    \begin{equation}
        \norm{\tilde\rho_{AK}-\mu\id_A\otimes\Psi_K}_1=\tr[\Pi(\tilde\rho_{AK}-\mu\id_A\otimes\Psi_K)]-\tr[(\id-\Pi)(\tilde\rho_{AK}-\mu\id_A\otimes\Psi_K)].
    \end{equation}
    Subtracting this from $\tr[\tilde\rho_{AK}+\mu\id_A\otimes\Psi_K]$ and dividing by two, we have
    \begin{equation}
        \tr[(\id-\Pi)\tilde\rho_{AK}]+\mu\tr[\Pi(\id_A\otimes\Psi_K)]=\frac{1}{2}\Big(\tr[\tilde\rho_{AK}+\mu\id_A\otimes\Psi_K]-\norm{\tilde\rho_{AK}-\mu\id_A\otimes\Psi_K}_1\Big).
    \end{equation}
    The left-hand side contains the probability that the test rejects $\tilde\rho_{AK}$ and, with the factor $\mu d_A$, the probability that it accepts $\tau_A\otimes\Psi_K$. The right-hand side can be bounded with the inequality $\frac{1}{2}(\tr[X+Y]-\norm{X-Y}_1)\leq\tr[X^{1/2}Y^{1/2}]$, which holds for all positive semi-definite operators $X$ and $Y$~\cite{ACMBMAV07}. Together with~\Cref{eq:overlap_small}, this gives
    \begin{equation}
        \tr[(\id-\Pi)\tilde\rho_{AK}]+\mu\tr[\Pi(\id_A\otimes\Psi_K)]\leq\sqrt{\mu}\tr\Bigl[\tilde\rho_{AK}^{1/2}(\id_A\otimes\Psi_K)^{1/2}\Bigr]\leq\sqrt{\mu}2^{-\frac{1}{2}H_{\min}^\varepsilon(A|D)_\rho}.
    \end{equation}
    Let us now choose $\mu=\eta^22^{H_{\min}^\varepsilon(A|D)_\rho}$, for which the right-hand side is equal to $\eta$. Since both terms on the left-hand side are non-negative, each of them is at most $\eta$, i.e.,
    \begin{equation}
    \label{eq:test_two_errors}
        \tr[(\id-\Pi)\tilde\rho_{AK}]\leq\eta\quad\text{and}\quad\tr[\Pi(\id_A\otimes\Psi_K)]\leq\frac{\eta}{\mu}=\frac{1}{\eta}2^{-H_{\min}^\varepsilon(A|D)_\rho}.
    \end{equation}

    The first bound is on the state $\tilde\rho_{AK}$, whereas the false positives of the test are defined with $\Psi_{AK}$. However, the two states are close in purified distance, and we have
    \begin{equation}
        \alpha(\Pi)=\tr[(\id-\Pi)\Psi_{AK}]=\tr[(\id-\Pi)\tilde\rho_{AK}]+\tr[(\id-\Pi)(\Psi_{AK}-\tilde\rho_{AK})]\leq\eta+\varepsilon=\delta.
    \end{equation}
    Here we used that, since $0\leq\id-\Pi\leq\id$, the second term is at most the trace of the positive part of $\Psi_{AK}-\tilde\rho_{AK}$, which is equal to $\frac{1}{2}\norm{\Psi_{AK}-\tilde\rho_{AK}}_1+\frac{1}{2}(1-\tr\tilde\rho_{AK})$ and is bounded by $P(\Psi_{AK},\tilde\rho_{AK})\leq\varepsilon$~\cite[Lemma 6]{TCR10}.

    The test $\Pi$ acts on $AK$ and has $\alpha(\Pi)\leq\delta$. Hence it is allowed in the minimisation in $\Hst{A}{D}^{\delta}_\rho$. Inserting the second bound of~\Cref{eq:test_two_errors} in~\Cref{eq:count_spacelike}, its count satisfies
    \begin{equation}
        N(\Pi)\leq\frac{d_A}{\eta(1-\delta)}2^{-H_{\min}^\varepsilon(A|D)_\rho},
    \end{equation}
    implying
    \begin{equation}
        \Hst{A}{D}^{\delta}_\rho\geq\log d_A-\log N(\Pi)\geq H_{\min}^\varepsilon(A|D)_\rho-\log\frac{1}{\eta}-\log\frac{1}{1-\delta}.
    \end{equation}
\end{proof}

The two lemmas above establish upper and lower bounds on the spacetime conditional entropy in terms of the smooth min-entropy. With a single error parameter, they take the form of~\Cref{eq:sandwich} of the main text.

\begin{corollary}
\label{cor:sandwich}
Let $[\alg{A}, \alg{D}]=0$. Then, for $\delta \in (0,\frac{1}{6})$,
\begin{equation}
\label{eq:sandwich_SM}
    H_{\min}^{\delta/2}(A|D)-\log\frac{4}{\delta}\leq\Hst{A}{D}^{\delta}\leq H_{\min}^{\sqrt{6\delta}}(A|D)+2\log\frac{1}{\delta} .
\end{equation}
\end{corollary}
\begin{proof}
    In~\Cref{lemma:lower_bound}, let us choose $\varepsilon=\eta=\frac{\delta}{2}$, for which $\eta+\varepsilon = \delta$, and we have
    \begin{equation}
        \Hst{A}{D}^{\delta}\geq H_{\min}^{\delta/2}(A|D) - \log\frac{2}{\delta}-\log\frac{1}{1-\delta}.
    \end{equation}
    Then, in the upper bound of~\Cref{lemma:upper_bound}, we choose $\alpha=\delta$ and $\gamma=\delta^2$, which gives $\varepsilon=\sqrt{2\delta+4\delta}=\sqrt{6\delta}$. Here we need $\delta< \frac{1}{6}$ since $\varepsilon< 1$. Thus,
    \begin{equation}
        \Hst{A}{D}^{\delta} \leq H^{\sqrt{6\delta}}_{\min} (A|D) +\log \frac{1}{\delta^2}.
    \end{equation}
    The claim follows because $\delta<\frac{1}{2}$ implies $\frac{1}{1-\delta}\leq2$.
\end{proof}

We conclude this section by noting that, for space-like separated $A$ and $D$, the spacetime conditional entropy coincides with a known quantity. As in the proofs above, let $\ket{\Psi}\in\cH_A\otimes\cH_K\otimes\cH_D$ be the purification of $\rho$, where $K$ includes the remaining degrees of freedom $H$ and the purifying system $E$. Bob's tests are the POVM elements $\Pi$ on $AK$ and, by~\Cref{lem:twirl_Weyl}, the count is $N(\Pi)=d_A\tr[\Pi(\id_A\otimes\Psi_K)]/\tr[\Pi\Psi_{AK}]$. Since this ratio does not change if $\Pi$ is multiplied by a constant, we have for all $\alpha\in[0,1)$
\begin{equation}
\label{eq:hyp_test_identity}
    \Hst{A}{D}^{\alpha}_\rho=-\log\min_{\Pi:\tr[\Pi\Psi_{AK}]\geq1-\alpha}\frac{\tr[\Pi(\id_A\otimes\Psi_K)]}{1-\alpha}=D_H^{1-\alpha}(\Psi_{AK}\|\id_A\otimes\Psi_K),
\end{equation}
where $D_H$ is the hypothesis-testing relative entropy~\cite{WR12} in the convention of~\cite{DKFRR13}. In the notation of the latter work, $\Hst{A}{D}^{\alpha}_\rho=-H_H^{1-\alpha}(A|K)_\Psi$. The bounds of~\Cref{lemma:upper_bound,lemma:lower_bound} are thus bounds on this hypothesis-testing entropy in terms of the smooth min-entropy of the complementary system, and the spacetime conditional entropy extends it to subsystems which are not space-like separated.

\section{Properties of the spacetime conditional entropy}
In this section we prove the properties of the spacetime conditional entropy that are discussed in the main text: strong subadditivity, the chain rule, the relation to the smooth max-entropy and the asymptotic equipartition property. We start with two elementary consequences of the definition of~\Cref{def:conditional_entropy}. First, it is easy to see that the quantity is non-decreasing in $\alpha$. Moreover, since the trivial test $\Pi=\id$ is always allowed and has $N(\id)=d_A^2$, and since $N(\Pi)\geq1$ for every test,
\begin{equation}
    -\log d_A\leq\Hst{A}{D}^{\alpha}_\rho\leq\log d_A .
\end{equation}

\subsection{Strong subadditivity}
\label{sec:SSA}
The following property portrays mathematically the concept that forgetting information cannot decrease uncertainty. In the context of our task, this is saying that if Bob cannot access $D$ and $\tilde{D}$ then certainly the number of undetected disturbances is at least as large as in the case where Bob cannot access $D$ only.
\begin{theorem}[Strong subadditivity]
\label{thm:ssa_smooth}
Consider a finite-dimensional Hilbert space $\cH_P$, a state $\rho\in\cS(\cH_P)$, a subsystem $A$ with algebra $\alg{A}$ and two unital $*$-subalgebras $\alg{D},\alg{\tilde{D}}\subseteq\cB(\cH_P)$. Then, for any $\alpha\in[0,1)$,
\begin{equation}
    \Hst{A}{D}^{\alpha}_\rho \geq \Hst{A}{D\tilde{D}}^{\alpha}_\rho,
\end{equation}
where $D\tilde{D}$ denotes the algebra $\alg{D}\vee\alg{\tilde{D}}$.
\end{theorem}
\begin{proof}
     Let $\Pi\in(\alg{D}\vee\alg{\tilde{D}})^c$ achieve the minimum on the right-hand side. Since $\alg{D}\subseteq\alg{D}\vee\alg{\tilde{D}}$, we have $(\alg{D}\vee\alg{\tilde{D}})'\subseteq\alg{D}'$. Thus, $\Pi\in\alg{D}^c$ and the same measurement is allowed in the minimisation on the left-hand side. The quantities $\alpha(\Pi)$ and $N(\Pi)$ depend only on $\Pi$ and $\ket\Psi$, not on the algebra $\Pi$ is required to commute with. Thus, the left-hand side is at least $\log d_A-\log N(\Pi)$, which is the right-hand side.
\end{proof}

\subsection{Chain rule}
\begin{theorem}[Chain rule]
\label{eq:chain_rule}
     Consider a finite-dimensional Hilbert space $\cH_P$, a state $\rho\in\cS(\cH_P)$, subsystems $A$ and $B$ with algebras $\alg{A}$ and $\alg{B}$ such that $[\alg{A},\alg{B}]=0$, and a unital $*$-subalgebra $\alg{D}\subseteq\cB(\cH_P)$. Assume that the twirl over $B$ maps $\alg{D}^c$ into itself, i.e., $\sum_lV_l^\dagger XV_l\in\alg{D}^c$ for all $X\in\alg{D}^c$, where $\{V_l\}_l$ are the Weyl operators of $B$. If $D$ is a subsystem, this condition holds if and only if the twirls over $B$ and over $D$ commute. Let $\alpha_1,\alpha_2\in[0,1)$ and $\nu\in(0,1]$ be such that $\alpha=\alpha_2+2\sqrt{\alpha_1}+2\sqrt{\nu}<1$. Then,
     \begin{align}
     \label{eq:chainrule_1}
        \Hst{AB}{D}^{\alpha}_\rho&\geq\Hst{A}{BD}^{\alpha_1}_\rho+\Hst{B}{D}^{\alpha_2}_\rho-\log\frac{1}{\nu}-\log\frac{1}{1-\alpha},
    \end{align}
    where $AB$ denotes the subsystem with algebra $\alg{A}\vee\alg{B}$ and $BD$ denotes the algebra $\alg{B}\vee\alg{D}$. Moreover, for $0<\delta\leq\frac{1}{64}$,
    \begin{equation}
    \label{eq:chainrule_eta}
        \Hst{AB}{D}^{4\sqrt{\delta}}_\rho\geq\Hst{A}{BD}^{\delta}_\rho+\Hst{B}{D}^{\delta}_\rho-\log\frac{2}{\delta} .
    \end{equation}
\end{theorem}

\begin{proof}
Let $\ket{\Psi}$ be a purification of $\rho$ which is suitable in the sense of~\Cref{cor:purification}, and let $\Pi_1\in (\alg{B}\vee\alg{D})^c$ and $\Pi_2\in \alg{D}^c$ be projectors which achieve the minimum in, respectively, $\Hst{A}{BD}^{\alpha_1}_\rho$, with count $N_1$, and $\Hst{B}{D}^{\alpha_2}_\rho$, with count $N_2$. Let us denote by $\{W_k\}_k$ and $\{V_l\}_l$ the Weyl operators of $A$ and $B$. Since $[\alg{A},\alg{B}]=0$, the joint algebra $\alg{A}\vee\alg{B}$ defines a subsystem $AB$ with dimension $d_Ad_B$, and its count can be evaluated with the products $\{W_kV_l\}_{k,l}$ (\Cref{sec:false_negatives}).
On the right-hand side of~\Cref{eq:chainrule_1}, we have 
\begin{equation}
   \Hst{A}{BD}^{\alpha_1}_\rho+\Hst{B}{D}^{\alpha_2}_\rho =  \log d_Ad_B-\log N_1N_2.
\end{equation}
Thus, it is sufficient to find a POVM element $\Pi\in\alg{D}^c$ with $\alpha(\Pi)\leq \alpha$ whose count for $AB$ is at most $N_1N_2/(\nu(1-\alpha))$.

Let us consider the twirl of $\Pi_2$ over $B$, $G=\sum_l V_l^\dagger \Pi_2 V_l$. Then, by definition:
\begin{equation}
   \bra{\Psi}G\ket{\Psi} = \sum_l \bra{\Psi} V_l^\dagger \Pi_2 V_l \ket{\Psi} = N_2(1-\alpha(\Pi_2))\leq N_2 .
\end{equation}
The operator $G$ is in $\alg{D}^c$ by assumption, and it commutes with $V_m$ for all $m = 0, \dots, d_{B}^2-1$ by~\Cref{lem:twirl_Weyl}.

Let $G=\sum_i \lambda_i \ketbra{i}$ be the spectral decomposition of $G$. For $\mu > 0$, we define the operator $P_\mu$ as $ P_\mu = \sum_{i:\lambda_i < \mu} \ketbra{i}$, i.e., $P_\mu$ projects onto the eigenspaces of $G$ with eigenvalues smaller than $\mu$ (this is analogous to Step~2 of the proof of~\Cref{lemma:upper_bound}).
Since $P_\mu$ is a function of $G$, it is in $\alg{D}^c$ and it commutes with $V_l$ for all $l$. By construction, we have $P_\mu GP_\mu \leq \mu P_\mu$ and $\mu (\id - P_\mu)\leq G$. The latter implies
\begin{equation}
    \label{eq:cutoff_weight}
    \norm{(\id-P_\mu)\ket{\Psi}}^2=\bra{\Psi}(\id-P_\mu)\ket{\Psi}\leq\frac{1}{\mu}\bra{\Psi}G\ket{\Psi}.
\end{equation}
We now choose $\mu=N_2/\nu$ and denote simply by $P$ the corresponding $P_\mu$. With this choice,~\Cref{eq:cutoff_weight} gives $
    \norm{(\id-P)\ket{\Psi}}^2\leq \nu$.

Let us now define the POVM element
\begin{equation}
    \Pi=\Pi_1P\Pi_2P\Pi_1 ,
\end{equation}
which is in $\alg{D}^c$ because $\Pi_2,P\in\alg{D}^c$ (see above) and $\Pi_1\in(\alg{B}\vee\alg{D})^c\subseteq\alg{D}^c$.
Let us first evaluate the false positives associated with $\Pi$. Using the triangle inequality, we have
\begin{equation}
    \norm{P\Pi_1\ket{\Psi}-\ket{\Psi}}\leq\norm{P(\id-\Pi_1)\ket{\Psi}}+\norm{(\id-P)\ket{\Psi}}\leq \norm{(\id-\Pi_1)\ket{\Psi}}+\norm{(\id-P)\ket{\Psi}}\leq\sqrt{\alpha_1}+\sqrt{\nu},
\end{equation}
where we used that $\Pi_1$ is a projector, so that $\norm{(\id-\Pi_1)\ket{\Psi}}^2 = \bra{\Psi}(\id-\Pi_1)\ket{\Psi} = \alpha(\Pi_1) \leq \alpha_1$, and that $\norm{(\id-P)\ket{\Psi}}^2\leq \nu$.

Thus, for $\alpha(\Pi)$ we have
\begin{equation}
\label{eq:alpha_error}
\begin{split}
    \sqrt{1-\alpha(\Pi)}= \norm{\Pi_2^{1/2}P\Pi_1\ket{\Psi}}
    &\geq \norm{\Pi_2^{1/2}\ket{\Psi}}-\norm{\Pi_2^{1/2}\left(P\Pi_1\ket{\Psi}-\ket{\Psi}\right)}\\
    &\geq \sqrt{1-\alpha_2}-\sqrt{\alpha_1}-\sqrt{\nu} ,
\end{split}
\end{equation}
where we used that $\Pi_2\leq\id$ and $\lVert\Pi_2^{1/2}\ket{\Psi}\rVert^2=1-\alpha(\Pi_2)\geq1-\alpha_2$. Notice that the right-hand side is positive, since the hypothesis $\alpha=\alpha_2+2\sqrt{\alpha_1}+2\sqrt{\nu}<1$ implies $\sqrt{\alpha_1}+\sqrt{\nu}<\frac{1}{2}(1-\alpha_2)\leq\sqrt{1-\alpha_2}$. Thus, taking the square and using $\sqrt{1-\alpha_2}\leq1$, we get
\begin{equation}
\label{eq:alpha_error_2}
    1-\alpha(\Pi)\geq\left(\sqrt{1-\alpha_2}-\sqrt{\alpha_1}-\sqrt{\nu}\right)^2\geq 1-\alpha_2-2\sqrt{\alpha_1}-2\sqrt{\nu}=1-\alpha.
\end{equation}

For the count, recall that for all $l$, $V_l$ commutes with $\Pi_1$, $P$ and $W_k$ for all $k$. Hence,
\begin{equation}
\begin{split}
    \sum_{k,l} \bra{\Psi}V_l^\dagger W_k^\dagger \Pi  W_k V_l\ket{\Psi}
    &= \sum_{k} \bra{\Psi}W_k^\dagger \Pi_1P\left(\sum_l V_l^\dagger\Pi_2 V_l\right) P\Pi_1  W_k \ket{\Psi}\\
    &= \sum_{k} \bra{\Psi}W_k^\dagger \Pi_1PGP\Pi_1  W_k \ket{\Psi}\\
    &\leq \mu \sum_{k} \bra{\Psi}W_k^\dagger \Pi_1 W_k \ket{\Psi}= \mu N_1(1-\alpha(\Pi_1))\leq \frac{N_1N_2}{\nu} ,
\end{split}
\end{equation}
where in the last step we used that $\mu=N_2/\nu$. Finally, the count for $AB$ satisfies
\begin{equation}
    N(\Pi) = \frac{ \sum_{k,l} \bra{\Psi}V_l^\dagger W_k^\dagger \Pi  W_k V_l\ket{\Psi}}{1-\alpha(\Pi)} \leq \frac{N_1 N_2}{\nu (1-\alpha)},
\end{equation}
which proves~\Cref{eq:chainrule_1}.

For~\Cref{eq:chainrule_eta}, we choose $\alpha_1=\alpha_2=\nu = \delta \leq \frac{1}{64}$, for which the first inequality in~\Cref{eq:alpha_error_2} gives
\begin{equation}
    1-\alpha(\Pi)\geq\left(\sqrt{1-\delta}-2\sqrt{\delta}\right)^2\geq1-4\sqrt{\delta} \geq \frac{1}{2}.
\end{equation}
Thus, $\alpha(\Pi)\leq 4\sqrt{\delta}$ and the count of $\Pi$ for $AB$ satisfies
\begin{equation}
    N(\Pi) \leq \frac{N_1N_2}{\delta (1-\alpha(\Pi))} \leq \frac{2N_1N_2}{\delta}.
\end{equation}
The assumption $\delta\leq\frac{1}{64}$ only serves to simplify the correction term: for all $\delta$ with $\delta+4\sqrt{\delta}<1$, the same argument gives $\log\frac{1}{\delta}+\log\frac{1}{1-4\sqrt{\delta}}$ instead of $\log\frac{2}{\delta}$.

It remains to show the equivalent form of the condition on $\alg{D}$ if $D$ is a subsystem. By~\Cref{lem:twirl_Weyl}, the twirls over $B$ and over $D$ are, up to normalisation, the orthogonal projections, with respect to the Hilbert--Schmidt inner product, onto $\alg{B}'\otimes\cB(\cH_E)$ and onto $\alg{D}^c$. The claim then follows since two such projections commute if and only if one of them maps the image of the other into itself.
\end{proof}

The assumption of~\Cref{eq:chain_rule} on the twirl over $B$ ensures that $G\in\alg{D}^c$ and it is satisfied if $[\alg{B},\alg{D}]=0$, since the Weyl operators of $B$ are then elements of $\alg{D}^c$. This is the setting of the usual chain rule: $\alg{B}\vee\alg{D}$ is the algebra of a composite system $BD$, with $B$ and $D$ as its tensor factors, if and only if the two algebras commute.

The assumption is, however, weaker than commutation. As remarked in the main text, the definition of~\Cref{def:conditional_entropy} allows for conditioning on an arbitrary unital $*$-algebra, so that $\Hst{A}{BD}^{\alpha}_\rho$ is well defined, and~\Cref{thm:ssa_smooth} holds, even if $B$ and $D$ are not space-like separated. In this case the assumption is satisfied, for instance, if one of the two algebras contains the other, or if conjugation with the operators of an orthogonal basis of unitaries of $\alg{B}$ maps $\alg{D}$ to itself. An example of the latter is a Clifford circuit with $B$ a set of input qubits and $D$ a set of output qubits: conjugation with a Pauli operator of $B$ maps every Pauli operator to itself up to a sign, and hence $\alg{D}$ to itself. The chain rule thus also covers configurations in which $B$ lies in the past of $D$.

If the assumption on the twirl does not hold, two weaker statements remain. Both are valid for an arbitrary unital $*$-subalgebra $\alg{D}\subseteq\cB(\cH_P)$.

First, one can enlarge the conditioning algebra in the entropy of $B$. Let $\alg{\tilde{D}}\supseteq\alg{D}$ be an algebra for which the twirl over $B$ does map $\alg{\tilde{D}}^c$ into itself. A test for $B$ given $\tilde{D}$ is in particular a test for $B$ given $D$, so the proof of~\Cref{eq:chain_rule} goes through with such a test as $\Pi_2$, and for the same parameters
\begin{equation}
\label{eq:chain_tilde}
    \Hst{AB}{D}^{\alpha}_\rho\geq\Hst{A}{BD}^{\alpha_1}_\rho+\Hst{B}{\tilde{D}}^{\alpha_2}_\rho-\log\frac{1}{\nu}-\log\frac{1}{1-\alpha} .
\end{equation}

Second, there is a bound without any assumption. Let $\Pi_1\in(\alg{B}\vee\alg{D})^c\subseteq\alg{D}^c$ be a test which achieves the minimum in $\Hst{A}{BD}^{\alpha}_\rho$, with count $N_1$. It is also a test for $AB$ given $D$, and since it commutes with the Weyl operators of $B$, each of them contributes $N_1$ to the count: its count for $AB$ is $d_B^2N_1$. Thus, for all $\alpha\in[0,1)$,
\begin{equation}
\label{eq:chain_general}
    \Hst{AB}{D}^{\alpha}_\rho\geq\log d_Ad_B-\log d_B^2N_1=\Hst{A}{BD}^{\alpha}_\rho-\log d_B .
\end{equation}
This is what~\Cref{eq:chain_tilde} gives for the choice $\alg{\tilde{D}}=\alg{B}\vee\alg{D}$, which is always possible and for which $\Hst{B}{\tilde{D}}^{\alpha_2}_\rho=-\log d_B$, but without the correction terms and with the same parameter $\alpha$ on both sides.

\subsection{Max-entropy}
\label{sec:max_entropy}

The spacetime conditional entropy of~\Cref{def:conditional_entropy} is defined for all $\alpha\in[0,1)$. For small values of $\alpha$, it reduces to the smooth min-entropy~(\Cref{cor:sandwich}). In the opposite regime, where $\alpha=1-\varepsilon$ is close to one, Bob's test is only required to accept the undisturbed state with a small probability $\varepsilon$, and the same quantity generalises the smooth max-entropy.

\begin{prop}[Recovery of max-entropy]
\label{prop:max_entropy}
    Let $[\alg{A},\alg{D}]=0$. Then, for $0<\varepsilon<1$,
    \begin{equation}
    \label{eq:max_entropy}
        H_{\max}^{\sqrt{\varepsilon}}(A|D)_\rho\leq\Hst{A}{D}^{1-\varepsilon}_\rho\leq H_{\max}^{\sqrt{\varepsilon/32}}(A|D)_\rho+\log\frac{64}{\varepsilon} .
    \end{equation}
\end{prop}
\begin{proof}
    We use the notation of the proof of~\Cref{lemma:upper_bound}: the purification of $\rho$ is $\ket{\Psi}_{AKD}$ and the tests are the POVM elements $\Pi$ on $AK$. Let us first give an intuition of how the proof works. In \textbf{(Step 1)} we rewrite the entropy in terms of the best ratio between two acceptance probabilities and use duality to turn the claim into two bounds on the smooth min-entropy of $A$ given $K$. In \textbf{(Step 2)} we use a result of~\cite{RLD26} to show that if no allowed test achieves a better ratio, then $\Psi_{AK}$ is close to a state with large min-entropy. In \textbf{(Step 3)} we use the optimal test to show the converse: a state with much larger min-entropy cannot be close to $\Psi_{AK}$.

        \textbf{Step 1:} As shown in Step 1 of the proof of~\Cref{lemma:upper_bound}, the count is $N(\Pi)=d_A\tr[\Pi(\id_A\otimes\Psi_K)]/\tr[\Pi\Psi_{AK}]$, and a test is allowed in $\Hst{A}{D}^{1-\varepsilon}_\rho$ if and only if it accepts $\Psi_{AK}$ with probability at least $\varepsilon$. Hence,
    \begin{equation}
    \label{eq:max_ratio}
        2^{-\Hst{A}{D}^{1-\varepsilon}_\rho}=\min_{\Pi:\tr[\Pi\Psi_{AK}]\geq\varepsilon}\frac{\tr[\Pi(\id_A\otimes\Psi_K)]}{\tr[\Pi\Psi_{AK}]}=:r,
    \end{equation}
    i.e., no allowed test accepts $\tau_A\otimes\Psi_K$ with less than $r/d_A$ times the probability with which it accepts $\Psi_{AK}$. By~\Cref{eq:hyp_test_identity}, $r=2^{-D_H^{\varepsilon}(\Psi_{AK}\|\id_A\otimes\Psi_K)}$.
    Since $\Psi_{AKD}$ is pure, the duality between the smooth min- and max-entropies~\cite{TCR10} gives $H_{\max}^{\varepsilon'}(A|D)_\rho=-H_{\min}^{\varepsilon'}(A|K)_\Psi$ for every smoothing parameter $\varepsilon'$. Our goal is thus to show that
    \begin{equation}
    \label{eq:max_goal}
        H_{\min}^{\sqrt{\varepsilon}}(A|K)_\Psi\geq\log r \qquad\textup{and}\qquad H_{\min}^{\sqrt{\varepsilon/32}}(A|K)_\Psi\leq\log r+\log\frac{64}{\varepsilon}.
    \end{equation}
    The first bound sharpens~\cite[Proposition~4.1]{DKFRR13}, where the smoothing parameter is $\sqrt{2\varepsilon}$.
    
    \textbf{Step 2:} For the first bound we need a state which is close to $\Psi_{AK}$ and bounded by $\frac{1}{r}\id_A\otimes\Psi_K$, since by definition every such state has min-entropy at least $\log r$. Such a state exists by~\cite[Theorem~12]{RLD26}. Applied to the states $\Psi_{AK}$ and $\tau_A\otimes\Psi_K$, where $\tau_A$ is the maximally mixed state, this theorem states that, for every $\varepsilon\in(0,1)$, the max-relative entropy of $\Psi_{AK}$ with respect to $\tau_A\otimes\Psi_K$, smoothed in purified distance with parameter $\sqrt{\varepsilon}$, is at most $\log\frac{\varepsilon}{\beta}$. Here $\beta$ is the minimum of $\tr[\Pi(\tau_A\otimes\Psi_K)]$ over the POVM elements $\Pi$ with $\tr[\Pi\Psi_{AK}]\geq\varepsilon$. In other words, there is a state $\tilde\rho_{AK}$ with
    \begin{equation}
        P(\Psi_{AK},\tilde\rho_{AK})\leq\sqrt{\varepsilon}\qquad\textup{and}\qquad\tilde\rho_{AK}\leq\frac{\varepsilon}{\beta}\tau_A\otimes\Psi_K.
    \end{equation}
    By~\Cref{eq:max_ratio}, every test with $\tr[\Pi\Psi_{AK}]\geq\varepsilon$ satisfies $\tr[\Pi(\id_A\otimes\Psi_K)]\geq r\tr[\Pi\Psi_{AK}]\geq r\varepsilon$, so that $\beta\geq r\varepsilon/d_A$. Hence,
    \begin{equation}
        \tilde\rho_{AK}\leq\frac{d_A}{r}\tau_A\otimes\Psi_K=2^{-\log r}\id_A\otimes\Psi_K,
    \end{equation}
    so that $H_{\min}(A|K)_{\tilde\rho}\geq\log r$. Since $\tilde\rho_{AK}$ is in the feasible set of the maximisation in the definition of $H_{\min}^{\sqrt{\varepsilon}}(A|K)_\Psi$, we have $H_{\min}^{\sqrt{\varepsilon}}(A|K)_\Psi\geq H_{\min}(A|K)_{\tilde\rho}\geq\log r$, which is the first bound of~\Cref{eq:max_goal}.

    \textbf{Step 3:} For the second bound, let $\Pi$ be a test which achieves the minimum in~\Cref{eq:max_ratio}. The ratio does not change if $\Pi$ is multiplied by a constant, so we can assume that $\tr[\Pi\Psi_{AK}]=\varepsilon$, and then $\tr[\tr_A(\Pi)\Psi_K]=r\varepsilon$. As in the proof of~\Cref{lemma:upper_bound}, this bounds $\tr_A\Pi$ only on average over $\Psi_K$, whereas we need a bound at the operator level. We therefore cut off its large eigenvalues as in Step 2 of that proof: let $P$ be the spectral projector of $\tr_A\Pi$ for the eigenvalues at most $4r$, and $\Pi'=(\id_A\otimes P)\Pi(\id_A\otimes P)$. Then $\tr_A\Pi'\leq4r\id_K$ and
    \begin{equation}
        \norm{(\id-P)\ket{\Psi}}^2\leq\frac{1}{4r}\tr[\tr_A(\Pi)\Psi_K]=\frac{\varepsilon}{4}.
    \end{equation}
    The new test still accepts $\Psi_{AK}$ with a probability of order $\varepsilon$. Indeed,
    \begin{equation}
    \label{eq:cut_test_passes}
        \norm{\Pi'^{1/2}\ket{\Psi}}=\norm{\Pi^{1/2}P\ket{\Psi}}\geq\norm{\Pi^{1/2}\ket{\Psi}}-\norm{(\id-P)\ket{\Psi}}\geq\sqrt{\varepsilon}-\frac{\sqrt{\varepsilon}}{2}=\frac{\sqrt{\varepsilon}}{2},
    \end{equation}
    where we used that $\Pi\leq\id$ and $\lVert\Pi^{1/2}\ket{\Psi}\rVert^2=\tr[\Pi\Psi_{AK}]=\varepsilon$.

    Consider now a state $\tilde\rho_{AK}$ which achieves the maximum in $H_{\min}^{\sqrt{\varepsilon/32}}(A|K)_\Psi=:\lambda$, i.e., $P(\tilde\rho_{AK},\Psi_{AK})\leq\sqrt{\varepsilon/32}$ and $\tilde\rho_{AK}\leq2^{-\lambda}\id_A\otimes\sigma_K$ for a state $\sigma_K$. On the one hand, the operator bound on $\tr_A\Pi'$ implies that the test accepts this state with small probability,
    \begin{equation}
    \label{eq:smooth_state_fails}
        \tr[\Pi'\tilde\rho_{AK}]\leq2^{-\lambda}\tr[\tr_A(\Pi')\sigma_K]\leq2^{-\lambda}4r.
    \end{equation}
    On the other hand, $\tilde\rho_{AK}$ is close to $\Psi_{AK}$ and must therefore be accepted with a probability comparable to that of $\Psi_{AK}$. To see this, we use Uhlmann's theorem~(\Cref{lem:uhlmann}), which extends to subnormalised states by rescaling: enlarging $\cH_D$ if necessary, there is a purification $\ket{\varphi}$ of $\tilde\rho_{AK}$ with
    \begin{equation}
        \braket{\Psi}{\varphi}=F(\Psi_{AK},\tilde\rho_{AK})\geq\sqrt{1-\frac{\varepsilon}{32}}\geq1-\frac{\varepsilon}{32},
    \end{equation}
    so that $\norm{\ket{\varphi}-\ket{\Psi}}^2\leq2-2\braket{\Psi}{\varphi}\leq\frac{\varepsilon}{16}$. Together with~\Cref{eq:cut_test_passes} this gives
    \begin{equation}
        \sqrt{\tr[\Pi'\tilde\rho_{AK}]}=\norm{\Pi'^{1/2}\ket{\varphi}}\geq\norm{\Pi'^{1/2}\ket{\Psi}}-\norm{\ket{\varphi}-\ket{\Psi}}\geq\frac{\sqrt{\varepsilon}}{2}-\frac{\sqrt{\varepsilon}}{4}=\frac{\sqrt{\varepsilon}}{4}.
    \end{equation}
    Comparing with~\Cref{eq:smooth_state_fails}, we find $2^{-\lambda}4r\geq\frac{\varepsilon}{16}$, i.e., $\lambda\leq\log r+\log\frac{64}{\varepsilon}$, which is the second bound of~\Cref{eq:max_goal}.
\end{proof}

Notice that the quantity is non-decreasing in $\alpha$, so that this max-entropy is never smaller than the min-entropy, even if $A$ and $D$ are not space-like separated. Moreover, \Cref{thm:ssa_smooth,prop:many_copies} hold for all values $\alpha\in(0,1)$ of the parameter, i.e., strong subadditivity is satisfied and the limit of many copies is the same as for the min-entropy.
In the chain rule of~\Cref{eq:chain_rule}, $\alpha_2$ may be close to one, so that the entropy of $B$ given $D$ can be a max-entropy. Finally, the following chain rule is the analogue of the ones for the smooth max-entropy~\cite{VDTR13} and for the hypothesis-testing entropy~\cite[Corollary~5.1]{DKFRR13}.

\begin{prop}[Chain rule for the max-entropy]
\label{prop:chain_max}
    Consider a finite-dimensional Hilbert space $\cH_P$, a state $\rho\in\cS(\cH_P)$, subsystems $A$ and $B$ with algebras $\alg{A}$ and $\alg{B}$ such that $[\alg{A},\alg{B}]=0$, and a unital $*$-subalgebra $\alg{D}\subseteq\cB(\cH_P)$. Assume that the twirl over $B$ maps $\alg{D}^c$ into itself, i.e., $\sum_lV_l^\dagger XV_l\in\alg{D}^c$ for all $X\in\alg{D}^c$, where $\{V_l\}_l$ are the Weyl operators of $B$. Then, for $0<\varepsilon\leq1$,
    \begin{equation}
    \label{eq:chain_max}
        \Hst{AB}{D}^{1-\varepsilon}_\rho\leq\Hst{A}{BD}^{1-\varepsilon/4}_\rho+\Hst{B}{D}^{1-\varepsilon/4}_\rho+2,
    \end{equation}
    where $AB$ denotes the subsystem with algebra $\alg{A}\vee\alg{B}$ and $BD$ denotes the algebra $\alg{B}\vee\alg{D}$.
\end{prop}
\begin{proof}
    We use the notation of the proof of~\Cref{eq:chain_rule}: $\{W_k\}_k$ and $\{V_l\}_l$ are the Weyl operators of $A$ and $B$, and the count for $AB$ is evaluated with the products $W_kV_l$. Let us first give an intuition of how the proof works. In contrast to that proof, where two tests were combined into one, we now start from a test for $AB$ and have to split it into a test for $A$ given $BD$ and a test for $B$ given $D$. First we construct the two tests from the twirl over $B$ of the test for $AB$, in such a way that the product of their counts is controlled by the count for $AB$. Then, we fix the free parameter of the construction such that both tests accept the undisturbed state with probability at least $\frac{\varepsilon}{4}$.

    Let $\Pi\in\alg{D}^c$ be a test which achieves the minimum in $\Hst{AB}{D}^{1-\varepsilon}_\rho$, with count $N$ for $AB$. The count does not change if $\Pi$ is multiplied by a constant, so we can assume that $\bra{\Psi}\Pi\ket{\Psi}=\varepsilon$. Let us consider the twirl of $\Pi$ over $B$, $G=\sum_lV_l^\dagger\Pi V_l$. As in the proof of~\Cref{eq:chain_rule}, $G$ lies in $\alg{D}^c$ by assumption and commutes with $\alg{B}$, i.e., $G\in(\alg{B}\vee\alg{D})^c$. Moreover, $G\geq\Pi$, since $\Pi$ is the term with $l=0$, and by definition of the count
    \begin{equation}
    \label{eq:count_AB_G}
        N\varepsilon=\sum_{k,l}\bra{\Psi}V_l^\dagger W_k^\dagger\Pi W_kV_l\ket{\Psi}=\sum_k\bra{\Psi}W_k^\dagger GW_k\ket{\Psi},
    \end{equation}
    where we used that $W_k$ commutes with $V_l$.

    The operator $G$ is the natural candidate for the test for $A$ given $BD$, and $\Pi$ itself for the test for $B$ given $D$: by~\Cref{eq:count_AB_G} their counts would multiply to $N$. However, $G$ is not bounded by the identity. As in the proofs of~\Cref{lemma:upper_bound,eq:chain_rule}, we therefore cut off its large eigenvalues. For $\mu>0$, let $P$ be the spectral projector of $G$ for the eigenvalues at most $\mu$, and define
    \begin{equation}
        \Pi_1=\frac{1}{\mu}GP+(\id-P),
    \end{equation}
    i.e., $\Pi_1$ is $\frac{G}{\mu}$ where this is at most one, and the identity elsewhere. It is a POVM element in $(\alg{B}\vee\alg{D})^c$, because it is a function of $G$, and it satisfies $\Pi_1\leq\frac{G}{\mu}$. To keep the product of the counts under control, the test for $B$ has to be modified accordingly. Let
    \begin{equation}
        M=P+\sqrt{\mu}G^{-1/2}(\id-P) \qquad\textup{and}\qquad \Pi_2=M\Pi M,
    \end{equation}
    i.e., $M$ leaves the part where $G\leq\mu$ untouched and damps the part where $G$ is larger. Since $M$ is a function of $G$ with $0\leq M\leq\id$, the operator $\Pi_2$ is a POVM element in $\alg{D}^c$, and $M$ commutes with all $V_l$. The twirl of $\Pi_2$ over $B$ is then exactly a multiple of $\Pi_1$,
    \begin{equation}
    \label{eq:twirl_Pi2}
        \sum_lV_l^\dagger\Pi_2V_l=MGM=GP+\mu(\id-P)=\mu\Pi_1.
    \end{equation}
    Let $N_1$ be the count of $\Pi_1$ for $A$ and $N_2$ the count of $\Pi_2$ for $B$. Using $\Pi_1\leq\frac{G}{\mu}$ and~\Cref{eq:count_AB_G} for the first, and~\Cref{eq:twirl_Pi2} for the second, we find
    \begin{equation}
        N_1=\frac{\sum_k\bra{\Psi}W_k^\dagger\Pi_1W_k\ket{\Psi}}{\bra{\Psi}\Pi_1\ket{\Psi}}\leq\frac{N\varepsilon}{\mu\bra{\Psi}\Pi_1\ket{\Psi}} \qquad\textup{and}\qquad N_2=\frac{\mu\bra{\Psi}\Pi_1\ket{\Psi}}{\bra{\Psi}\Pi_2\ket{\Psi}},
    \end{equation}
    so that
    \begin{equation}
    \label{eq:product_counts}
        N_1N_2\leq\frac{N\varepsilon}{\bra{\Psi}\Pi_2\ket{\Psi}}.
    \end{equation}

    It remains to choose $\mu$ such that both tests accept $\ket{\Psi}$ with sufficiently large probability. The expectation $\bra{\Psi}\Pi_1\ket{\Psi}$ is continuous in $\mu$. For $\mu\to\infty$ it tends to zero, and for $\mu\to0$ it tends to the weight of $\ket{\Psi}$ on the support of $G$, which is at least $\bra{\Psi}\Pi\ket{\Psi}=\varepsilon$ because $\Pi\leq G$. We can thus choose $\mu$ such that
    \begin{equation}
        \bra{\Psi}\Pi_1\ket{\Psi}=\frac{\varepsilon}{4}.
    \end{equation}
    For this choice the damping changes $\ket{\Psi}$ only slightly. Indeed, $(\id-M)^2\leq\id-P\leq\Pi_1$, so that $\norm{(\id-M)\ket{\Psi}}^2\leq\frac{\varepsilon}{4}$ and
    \begin{equation}
        \sqrt{\bra{\Psi}\Pi_2\ket{\Psi}}=\norm{\Pi^{1/2}M\ket{\Psi}}\geq\norm{\Pi^{1/2}\ket{\Psi}}-\norm{(\id-M)\ket{\Psi}}\geq\sqrt{\varepsilon}-\frac{\sqrt{\varepsilon}}{2}=\frac{\sqrt{\varepsilon}}{2},
    \end{equation}
    where we used that $\Pi\leq\id$ and $\lVert\Pi^{1/2}\ket{\Psi}\rVert^2=\varepsilon$. Both tests thus accept $\ket{\Psi}$ with probability at least $\frac{\varepsilon}{4}$, i.e., $\Pi_1$ is allowed in the minimisation of $\Hst{A}{BD}^{1-\varepsilon/4}_\rho$ and $\Pi_2$ in that of $\Hst{B}{D}^{1-\varepsilon/4}_\rho$, and~\Cref{eq:product_counts} gives $N_1N_2\leq4N$. Therefore,
    \begin{equation}
        \Hst{A}{BD}^{1-\varepsilon/4}_\rho+\Hst{B}{D}^{1-\varepsilon/4}_\rho\geq\log d_Ad_B-\log N_1N_2\geq\log d_Ad_B-\log N-2=\Hst{AB}{D}^{1-\varepsilon}_\rho-2.
    \end{equation}
\end{proof}

\subsection{Asymptotic equipartition property}
Beyond the space-like case, the limit of many copies still has a single-letter expression. It is given by two states of Bob: the one he holds if nothing happened, and the one he holds if a uniformly random Weyl operator is applied to~$A$. In the situation of~\Cref{fig:task}, where Bob has access to $C$ and $E$, these are
\begin{equation}
\label{eq:omega_CE}
    \omega_{CE}=\tr_D\bigl[U\Psi_{ABE}U^\dagger\bigr] \qquad\textup{and}\qquad \bar\omega_{CE}=\tr_D\bigl[U(\tau_A\otimes\Psi_{BE})U^\dagger\bigr],
\end{equation}
i.e., $\bar\omega$ is Bob's state if $A$ is replaced by a maximally mixed system. For a general algebra $\alg{D}$, Bob's part is not a tensor factor, and we describe the two states by their expectation values on Bob's algebra $\alg{D}^c$.

\begin{prop}[Limit of many copies]
\label{prop:many_copies}
    Consider a state $\rho\in\cS(\cH_P)$ with purification $\ket{\Psi}_{PE}$, a subsystem $A$ and a unital $*$-subalgebra $\alg{D}\subseteq\cB(\cH_P)$. Let $\omega$ and $\bar\omega$ be the states on the algebra $\alg{D}^c$ defined by
    \begin{equation}
    \label{eq:omega_sigma}
        \omega(X)=\bra{\Psi}X\ket{\Psi},\qquad \bar\omega(X)=\frac{1}{d_A^2}\sum_{k=0}^{d_A^2-1}\bra{\Psi}W_k^\dagger XW_k\ket{\Psi} \qquad\forall X\in\alg{D}^c.
    \end{equation}
    Then, for every $\delta\in(0,1)$,
    \begin{equation}
    \label{eq:many_copies}
        \lim_{n\to\infty}\frac{1}{n}\Hst{A^n}{D^n}^{\delta}_{\rho^{\otimes n}}=D(\omega\|\bar\omega)-\log d_A ,
    \end{equation}
    where $D(\omega\|\bar\omega)=\tr[\rho_\omega(\log\rho_\omega-\log\rho_{\bar\omega})]$ is the relative entropy of the density operators of the two states, i.e., of the operators $\rho_\omega,\rho_{\bar\omega}\in\alg{D}^c$ with $\tr[\rho_\omega X]=\omega(X)$ and $\tr[\rho_{\bar\omega}X]=\bar\omega(X)$ for all $X\in\alg{D}^c$, and where $A^n$ and $D^n$ have the algebras $\alg{A}^{\otimes n}$ and $\alg{D}^{\otimes n}$ on $\cH_P^{\otimes n}$.
\end{prop}
\begin{proof}
    By definition of the count and of the two states in~\Cref{eq:omega_sigma}, for a test $\Pi\in\alg{D}^c$ we have
    \begin{equation}
    \label{eq:count_ratio}
        N(\Pi)=\frac{1}{\bra{\Psi}\Pi\ket{\Psi}}\sum_{k=0}^{d_A^2-1}\bra{\Psi}W_k^\dagger\Pi W_k\ket{\Psi}=d_A^2\frac{\bar\omega(\Pi)}{\omega(\Pi)},
    \end{equation}
    i.e., the count compares how often the test accepts Bob's state after a random Weyl operator with how often it accepts his undisturbed state. For $n$ copies the state $\rho^{\otimes n}$ has the purification $\ket{\Psi}^{\otimes n}$. Furthermore,  since the commutant of $\alg{D}^{\otimes n}$ is $(\alg{D}')^{\otimes n}$, Bob's tests are the POVM elements of $(\alg{D}^c)^{\otimes n}$, where we used that the commutant of a tensor product of unital $*$-subalgebras is the tensor product of their commutants.
The count for $A^n$ can be evaluated with the products of the Weyl operators of the individual copies of $A$ (\Cref{sec:false_negatives}). Averaging over these products is the same as averaging over the Weyl operators of each copy independently, so that Bob's two states are $\omega^{\otimes n}$ and $\bar\omega^{\otimes n}$, and the count of a test $\Pi\in(\alg{D}^c)^{\otimes n}$ is
    \begin{equation}
    \label{eq:count_ratio_n}
        N(\Pi)=d_A^{2n}\frac{\bar\omega^{\otimes n}(\Pi)}{\omega^{\otimes n}(\Pi)}.
    \end{equation}

    A test is allowed in $\Hst{A^n}{D^n}^{\delta}_{\rho^{\otimes n}}$ if and only if $\omega^{\otimes n}(\Pi)\geq1-\delta$. The ratio in~\Cref{eq:count_ratio_n} does not change if $\Pi$ is multiplied by a constant. Hence every allowed test can be rescaled to a test with the same ratio which accepts the undisturbed state with probability exactly $1-\delta$, and for such tests the ratio is $\bar\omega^{\otimes n}(\Pi)/(1-\delta)$. Rescaling in this way can only decrease $\bar\omega^{\otimes n}(\Pi)$, so that restricting to these tests does not change its minimum either. Therefore,
    \begin{equation}
    \label{eq:entropy_hypothesis_test}
        \Hst{A^n}{D^n}^{\delta}_{\rho^{\otimes n}}=-n\log d_A-\log\min_{\Pi:\omega^{\otimes n}(\Pi)\geq1-\delta}\bar\omega^{\otimes n}(\Pi)-\log\frac{1}{1-\delta}.
    \end{equation}
    The minimum on the right-hand side is the quantity of asymmetric hypothesis testing: if Bob has to decide whether his state is $\omega^{\otimes n}$ or $\bar\omega^{\otimes n}$, it is the smallest probability of wrongly accepting $\bar\omega^{\otimes n}$ among the tests which reject $\omega^{\otimes n}$ with probability at most $\delta$.

        The quantum Stein lemma is formulated for density operators and arbitrary tests, whereas here the tests are restricted to the algebra $(\alg{D}^c)^{\otimes n}$. This makes no difference, because the density operators of the two states are elements of this algebra. Indeed, let $T$ be an arbitrary test and let $\mathcal{E}(T)$ be its orthogonal projection onto the algebra with respect to the Hilbert--Schmidt inner product, i.e., the element of the algebra with $\tr[\mathcal{E}(T)X]=\tr[TX]$ for all $X$ in the algebra. Taking for $X$ the two density operators shows that $\mathcal{E}(T)$ accepts both states with the same probabilities as $T$. Moreover, $\mathcal{E}(T)$ is again a test. To see this, take for $X$ the projector onto the negative part of $\mathcal{E}(T)$, which is a function of $\mathcal{E}(T)$ and thus lies in the algebra. Then $\tr[\mathcal{E}(T)X]=\tr[TX]\geq0$, so that the negative part vanishes and $\mathcal{E}(T)\geq0$. Since the algebra contains the identity, $\mathcal{E}(\id)=\id$, and the same argument for $\id-T$ gives $\mathcal{E}(T)\leq\id$.
        By the quantum Stein lemma~\cite{HP91} and its strong converse~\cite{ON00}, for every $\delta\in(0,1)$,
    \begin{equation}
    \label{eq:stein}
        -\log\min_{\Pi:\omega^{\otimes n}(\Pi)\geq1-\delta}\bar\omega^{\otimes n}(\Pi)=nD(\omega\|\bar\omega)+o(n).
    \end{equation}
    The relative entropy is finite, since the term with $k=0$ in~\Cref{eq:omega_sigma} gives $\bar\omega\geq\omega/d_A^2$ and hence $D(\omega\|\bar\omega)\leq2\log d_A$. Inserting~\Cref{eq:stein} in~\Cref{eq:entropy_hypothesis_test}, the term $\log\frac{1}{1-\delta}$ does not depend on $n$, so that it vanishes when multiplying by $1/n$ and taking the limit $n\to\infty$, which gives~\Cref{eq:many_copies}.
\end{proof}

If $\alg{A}\subseteq\alg{D}$, Bob's observables commute with the Weyl operators of $A$, so that $\omega=\bar\omega$ and the limit is $-\log d_A$, in agreement with~\Cref{eq:present_future}. In the space-like case, on the other hand, the right-hand side of~\Cref{eq:many_copies} is the conditional von Neumann entropy.

\begin{corollary}[Recovery of conditional von Neumann entropy]
\label{thm:AEP_st}
Let $[\alg{A}, \alg{D}]=0$. Then, for every $\delta\in(0,1)$,
\begin{equation}
    \lim_{n\to\infty} \frac{1}{n} \Hst{A^n}{D^n}^{\delta}_{\rho^{\otimes n}} = H(A|D)_{\rho}.
\end{equation}
\end{corollary}
\begin{proof}
    Let us evaluate the states $\omega$ and $\bar\omega$ of~\Cref{prop:many_copies} for space-like separated $A$ and $D$. With $K$ as in the proof of~\Cref{lemma:upper_bound}, the tests are the POVM elements on $AK$. We have $\omega=\Psi_{AK}$ and, by~\Cref{lem:twirl_Weyl}, $\bar\omega=\tau_A\otimes\Psi_K$. Thus,
    \begin{equation}
        D(\omega\|\bar\omega)-\log d_A=H(K)_\Psi-H(AK)_\Psi=H(A|D)_\rho ,
    \end{equation}
    where in the last step we used that $\Psi_{AKD}$ is pure. The claim then follows from~\Cref{prop:many_copies}.
\end{proof}
    Notice that, for $\delta<\frac{1}{6}$, the claim also follows from~\Cref{cor:sandwich} applied to $n$ copies and from the asymptotic equipartition property (\Cref{thm:aep}). Indeed, the correction terms in~\Cref{eq:sandwich_SM} do not depend on $n$. Thus, they vanish when multiplying by $1/n$ and taking the limit $n\to\infty$, and both smooth min-entropies converge to $H(A|D)_\rho$.

As in the main text, we denote the limit of~\Cref{prop:many_copies} by $\Hst{A}{D}_\rho=D(\omega\|\bar\omega)-\log d_A$, also if $\alg{D}$ is not the algebra of a subsystem.

\begin{corollary}[Chain rule in the limit of many copies]
\label{cor:chain_limit}
    Under the assumptions of~\Cref{eq:chain_rule}, the limits of~\Cref{prop:many_copies} satisfy
    \begin{equation}
        \Hst{AB}{D}_\rho=\Hst{A}{BD}_\rho+\Hst{B}{D}_\rho.
    \end{equation}
\end{corollary}
\begin{proof}
    The assumptions also hold for $n$ copies, since the twirl over $B^n$ is the product of the twirls over the individual copies and thus maps $(\alg{D}^c)^{\otimes n}$ into itself.
Applying~\Cref{eq:chainrule_eta} with $\delta=\frac{1}{64}$ to $n$ copies, dividing by $n$ and taking the limit $n\to\infty$, the term $\log\frac{2}{\delta}$ vanishes. By~\Cref{prop:many_copies}, which holds for an arbitrary conditioning algebra and for every error parameter in $(0,1)$, the three entropies converge to their limits, which gives $\Hst{AB}{D}_\rho\geq\Hst{A}{BD}_\rho+\Hst{B}{D}_\rho$. The opposite inequality follows in the same way from~\Cref{eq:chain_max} with $\varepsilon=\frac{1}{2}$.
\end{proof}

Similarly, applying~\Cref{thm:ssa_smooth} to $n$ copies shows that the limit satisfies strong subadditivity, $\Hst{A}{D}_\rho\geq\Hst{A}{D\tilde{D}}_\rho$.

\section{Examples}

\subsection{Connection to the Choi--Jamiołkowski state of the evolving channel}
\label{sec:choi_connection}
Let $\cH_P \cong \cH_A\otimes \cH_B$ and let $D$ be an arbitrary subsystem of $\cH_P$, i.e., $\cH_P\cong\cH_C\otimes\cH_D$, for instance defined through a unitary $U_{CD|AB}$. Assume that the input state is $\rho_{AB}=\tau_A\otimes \rho_B$, which is maximally mixed on $A$. One can define the channel from $A$ to $D$ acting on all $\sigma_A\in\cB(\cH_A)$ as
\begin{equation}
    \cN_{D|A}(\sigma_A) = \tr_C\bigl(\cU_{CD|AB}(\sigma_A\otimes\rho_B)\bigr),
\end{equation}
where $\mathcal{U}_{CD|AB}(\cdot)=U_{CD|AB}(\cdot)U_{CD|AB}^\dagger$ is the unitary channel.
In this special case, where the state on $A$ is maximally mixed, the spacetime quantity connects naturally to the Choi--Jamiołkowski state of $\cN_{D|A}$, $J_{\tilde{A}D} = \cN_{D|A}(\Phi_{A\tilde{A}})$, where $\Phi_{A\tilde{A}}$ is the maximally entangled state. 

To show this, consider the purification of $\rho_{AB}$, $\Psi_{A\tilde{A}BE} = \Phi_{A\tilde{A}}\otimes \chi_{BE}$, where $\chi_{BE}$ is a purification of $\rho_B$, and $\Psi_{\tilde{A}ECD} = \cU_{CD|AB}(\Phi_{A\tilde{A}}\otimes \chi_{BE})$. Then $\Psi_{\tilde{A}D} = \tr_{CE}\bigl(\cU_{CD|AB}(\Phi_{A\tilde{A}}\otimes \chi_{BE})\bigr) = \cN_{D|A}(\Phi_{A\tilde{A}}) = J_{\tilde{A}D}$. We now want to show that for all $\alpha\in[0,1)$
\begin{equation}
    \Hst{A}{D}_{\rho}^{\alpha} = \Hst{\tilde{A}}{D}_{J}^{\alpha}.
\end{equation}
Here $\Hst{\tilde{A}}{D}^{\alpha}_J$ denotes the entropy for the system $\tilde{A}D$ in the state $J_{\tilde{A}D}$. By~\Cref{lem:purification} it can be evaluated on the purification $\Psi_{\tilde{A}ECD}$ of $J_{\tilde{A}D}$, in which $\tilde{A}$ and $D$ are space-like separated.
Let $X\in\cB(\cH_A)$. Since $\ket{\Phi}_{A\tilde{A}}$ is maximally entangled,
\begin{equation}
\label{eq:transpose_trick}
    (X_A\otimes\id_{\tilde{A}})\ket{\Phi}_{A\tilde{A}}=(\id_A\otimes X^T_{\tilde{A}})\ket{\Phi}_{A\tilde{A}},
\end{equation}
where the transpose is taken in the basis of $\ket{\Phi}_{A\tilde{A}}$. The transpose is linear, unital, and satisfies $(XY)^T=Y^TX^T$ and $(X^\dagger)^T=(X^T)^\dagger$.

The transpose also maps trace-zero unitaries on $A$ onto trace-zero unitaries on $\tilde{A}$, and the Weyl operators of $A$ are mapped onto an orthogonal basis of $\tilde A$. Indeed, for all $k=0,\dots, d_{A}^2-1$, 
\begin{itemize}
    \item $W_0^T=\id$,
    \item $(W_k^T)^\dagger W_k^T= (W_k^\dagger)^T W_k^T = (W_k W_k^\dagger)^T = \id^T=\id$,
    \item $\tr\bigl((W_{k'}^T)^\dagger W_k^T\bigr) = \tr\bigl((W_k W_{k'}^\dagger)^T\bigr) =  \tr(W_k W_{k'}^\dagger) = d_{A}\delta_{k,k'}$.
\end{itemize}
Thus, $\{W_k^T\}_k$ is an orthogonal basis of unitaries of $\tilde{A}$ which contains the identity, and can be used to evaluate the count for $\tilde{A}$ (\Cref{sec:false_negatives}).

For all $\Pi\in\alg{D}^c$ and all $k$, \Cref{eq:transpose_trick} implies
\begin{equation}
    \bra{\Psi} W_k^\dagger \Pi W_k\ket{\Psi} = \bra{\Psi} (W_k^T)^\dagger \Pi W_k^T\ket{\Psi} ,
\end{equation}
showing that the counts of $\Pi$ for $A$ and for $\tilde{A}$ are the same. This also holds for $\alpha(\Pi)$, which is independent of the system $A$ or $\tilde{A}$. This implies
\begin{equation}
     \Hst{A}{D}_{\rho}^{\alpha} = \Hst{\tilde{A}}{D}_{J}^{\alpha},
\end{equation}
since the same tests $\Pi\in\alg{D}^c$ are allowed in both optimisations.
The state $\Psi_{A\tilde{A}BE}$ on the space-like separated systems $\tilde{A}$ and $D$ reduces to 
\begin{equation}
    \tr_{CE}\cU_{CD|AB}(\Psi_{A\tilde{A}BE}) = J_{\tilde{A}D}.
\end{equation}
Since $\tilde{A}$ and $D$ are space-like separated, \Cref{thm:AEP_st} applies and, for every fixed $\delta\in(0,1)$, in the asymptotic limit we have
\begin{equation}
    \lim_{n\to \infty} \frac{1}{n}\Hst{A^n}{D^n}_{\rho^{\otimes n}}^{\delta} = \lim_{n\to \infty} \frac{1}{n}\Hst{\tilde{A}^n}{D^n}_{J^{\otimes n}}^{\delta} = H(\tilde{A}|D)_{J}.
\end{equation}

As an example, if the systems $B$ and $C$ are trivial, and $A$ evolves unitarily into $D$, the Choi--Jamiołkowski state of the channel is
\begin{equation}
    J_{\tilde{A}D} = (\id_{\tilde{A}}\otimes U_{D|A})\Phi_{A\tilde{A}}(\id_{\tilde{A}}\otimes U^\dagger_{D|A}),
\end{equation}
which is a pure maximally entangled state. Thus, $H(\tilde{A}|D)_{J} = -\log d_A$ and in the asymptotic limit
\begin{equation}
    \lim_{n\to \infty} \frac{1}{n}\Hst{A^n}{D^n}_{\rho^{\otimes n}}^{\delta} = -\log d_A.
\end{equation}
This shows that the entropy of a system, conditioned on its own future, behaves like the conditional entropy of a maximally entangled state.

\subsection{Classical-quantum channels}
\label{sec:classical_recovery}
In classical information theory, the distinction between space-like and time-like separated variables is irrelevant for the purpose of defining entropies. Indeed, consider two random variables $X$ and $Z$ such that $Z$ is obtained through classically processing $X$. Even though $Z$ is in the future of $X$, the conditional entropy $H(Z|X)$ is simply defined by taking a copy $\tilde{X}$ of $X$, and identifying the ``spacetime'' classical entropy as $H(Z|\tilde{X})$.
More generally, the same holds for a classical-quantum channel where a classical random variable is mapped to a quantum state (e.g., state preparation), as the input random variable can be copied to the future. For quantum-classical channels (e.g., measurements), however, this is no longer possible as the input quantum state is perturbed by the measurement.

Explicitly, let us consider $X$ with distribution $P_X$, a Hilbert space $\cH_S$ and a set of states $\rho^x_S \in \cS(\cH_S)$. Then a classical-quantum channel $\cE$ maps the state $\rho_X = \sum_x P_X(x) \ketbra{x}_X$ onto $\rho_{S}$ as
\begin{equation}
    \cE_{S|X}(\rho_X) = \sum_x P_X(x) \rho^x_S.
\end{equation}
In order to evaluate the entropy $H(S|X)$, one can introduce a copy of $X$, i.e.,
\begin{equation}
\label{eq:cl_copy}
    \rho_{X\tilde{X}} = \sum_x P_X(x) \ketbra{x}_X\otimes \ketbra{x}_{\tilde{X}} \quad \textup{and} \quad \sigma_{\tilde{X}S}=(\cE_{S|X}\otimes\mathrm{id}_{\tilde{X}})(\rho_{X\tilde{X}}) = \sum_x P_X(x)\ketbra{x}_{\tilde{X}}\otimes \rho^x_S.
\end{equation}
Thanks to linearity, the channel preserves a copy of $X$ in the future, and the entropy $H(S|X)$ is easily computed as $H(S|\tilde{X})_{\sigma}$.

We now want to show that our spacetime conditional entropy recovers the quantity above in the case of a classical-quantum channel. Let $\cH_P \cong \cH_X \otimes \cH_Q$, where $Q$ is any other system in $P$. We assume that the initial state is classical on $X$ and that the dynamics is unitarily controlled by $X$, i.e.,
\begin{equation}
\label{eq:cl_setup}
    \rho =\sum_x P_X(x) \ketbra{x}_X\otimes \rho^x_Q \quad \textup{and} \quad U_{XSS'|XQ}=\sum_x \ketbra{x}_X \otimes V^x_{SS'|Q},
\end{equation}
where $\rho^x_Q\in\cS(\cH_Q)$ are arbitrary states, so that $X$ may be correlated with other systems, and $V^x_{SS'|Q}$ are unitaries from $\cH_Q$ to $\cH_S\otimes\cH_{S'}\cong\cH_Q$. The unitaries are such that $\rho_S^x = \tr_{S'} (V^x \rho^x_Q V^{x\dagger})$, thus defining a classical-quantum channel. This description includes both the case where $Q$ is in a pure reference state $\ketbra{0}$, uncorrelated with $X$, so that $V^x$ prepares a purification of $\rho^x_S$, and the case where $S$ is a classical system $Z$ which is classically processed from two, possibly correlated, random variables $X$ and $Y$.

Let $\ket{\chi^x}_{QQ'}$ be a purification of $\rho_Q^x$. Then a purification of $\rho$ and its evolution are
\begin{equation}
\label{eq:cl_purification}
    \ket{\Psi}=\sum_x \sqrt{P_X(x)} \ket{x}_X \ket{x}_{\tilde{X}} \ket{\chi^x}_{QQ'} \quad \textup{and} \quad U\ket{\Psi}=\sum_x \sqrt{P_X(x)} \ket{x}_X \ket{x}_{\tilde{X}} \ket{\xi^x}_{SS'Q'},
\end{equation}
where $\ket{\xi^x}_{SS'Q'} = V^x_{SS'|Q}\ket{\chi^x}_{QQ'}$ and $\tr_{S'Q'}\xi^x=\rho^x_S$. Thus, the relevant subsystems are $X$ with algebra $\alg{X}=\cB(\cH_X)\otimes \id_Q$ and $S$ with algebra $\alg{S} = U^\dagger (\id_X\otimes \cB(\cH_S)\otimes \id_{S'})U$. Notice that these two subalgebras do not commute in general, meaning that $X$ and $S$ are not space-like separated. 

The copy of $X$ is provided by the purification: the purifying system $\tilde{X}$ plays the role of the copy in \Cref{eq:cl_copy}, in the same way as the reference system does for a maximally mixed input. To condition on it, we regard $\tilde{X}$ as a subsystem of the enlarged space $\cH_P\otimes\cH_{\tilde{X}}\otimes\cH_{Q'}$, which is in the pure state $\ket{\Psi}$, so that there is no further purifying system. 

Let us prove that for all $\alpha\in[0,1)$
\begin{equation}
\label{eq:c-q_channel_entropy}
    \Hst{S}{X}^{\alpha}_{\rho}=  \Hst{S}{\tilde{X}}^{\alpha}_{\Psi}.
\end{equation}
Consider a disturbance of $S$, i.e., an operator $W_S\in\cB(\cH_S)$ at the later time. In the Heisenberg picture it is the operator
\begin{equation}
\label{eq:cl_heisenberg}
    W=U^\dagger (\id_X\otimes W_S\otimes\id_{S'}) U = \sum_x \ketbra{x}_X \otimes W^x_{Q} \quad \textup{with} \quad W^x_Q=V^{x\dagger}(W_S\otimes\id_{S'})V^x,
\end{equation}
which does not change the value of $X$, so that
\begin{equation}
\label{eq:cl_disturbed}
     W\ket{\Psi} = \sum_x \sqrt{P_X(x)} \ket{x}_X \ket{x}_{\tilde{X}}  W^x_Q \ket{\chi^x}_{QQ'}.
\end{equation}

Now, let us consider the measurements $\Pi = \id_X\otimes \Theta_{\tilde{X}QQ'}$ and $\tilde\Pi = \id_{\tilde{X}}\otimes \Theta_{XQQ'}$, where the POVM elements $\Theta_{\tilde{X}QQ'}$ and $\Theta_{XQQ'}$ are equal up to changing the label from $\tilde{X}$ to $X$. The measurement $\Pi$ is allowed in the minimisation of $\Hst{S}{X}^{\alpha}_\rho$, as it commutes with $\alg{X}$, and $\tilde\Pi$ is allowed in the minimisation of $\Hst{S}{\tilde{X}}^{\alpha}_\Psi$, as it commutes with $\cB(\cH_{\tilde{X}})$. Conversely, every measurement allowed in either minimisation is of this form, so that the change of label is a one-to-one correspondence between the two sets of measurements. In addition, they have the same false positives and the same count since, by \Cref{eq:cl_disturbed} and the orthogonality of the vectors $\ket{x}$ on the system on which the measurement does not act,
\begin{equation}
\label{eq:cl_same_errors}
\begin{split}
    \bra{\Psi} W^\dagger \Pi W  \ket{\Psi} &= \sum_x P_X(x) \bra{x}_{\tilde{X}}\bra{\chi^x}W^{x\dagger}_Q\Theta_{\tilde{X}QQ'} W^x_Q \ket{\chi^x}\ket{x}_{\tilde{X}} \\
    &= \sum_x P_X(x) \bra{x}_{X}\bra{\chi^x}W^{x\dagger}_Q\Theta_{XQQ'} W^x_Q \ket{\chi^x}\ket{x}_{X} = \bra{\Psi} W^\dagger \tilde\Pi W  \ket{\Psi},
\end{split}
\end{equation}
where the equality between the first and second lines holds by noticing that a change of labels from $\tilde{X}$ to $X$ does not change the expression.
For $W=\id$ this is the equality of the false positives $\alpha$, and for the Weyl operators of $S$ that of the probabilities $p_k$. Thus, $\alpha$ and $N$ are the same for $\Pi$ and $\tilde\Pi$, implying~\Cref{eq:c-q_channel_entropy}.

The result has a very intuitive interpretation: when Bob cannot act on $X$ he can measure $\tilde{X}$ and extract the same information that he would have extracted from $X$. Notice that the algebras of $S$ and of $\tilde{X}$ commute, as $U$ does not act on $\tilde{X}$. Thus the two are space-like separated, with reduced state $\sigma_{\tilde{X}S} = \sum_x P_X(x) \ketbra{x}_{\tilde{X}}\otimes \rho_S^x$ as in \Cref{eq:cl_copy}. \Cref{eq:c-q_channel_entropy} applies to $n$ copies, since $\rho^{\otimes n}$ and $U^{\otimes n}$ are again of the form of~\Cref{eq:cl_setup}, and, using~\Cref{thm:AEP_st}, we have for every fixed $\delta\in(0,1)$
\begin{equation}
    \lim_{n\to\infty} \frac{1}{n} \Hst{S^n}{X^n}_{\rho^{\otimes n}}^{\delta} = H(S|\tilde{X})_{\sigma} = \sum_x P_X(x) H(\rho_S^x)
\end{equation}
as desired.

\end{document}